\documentclass[traditabstract]{aa}  
\usepackage{graphicx}

\usepackage[normalem]{ulem}

\usepackage{txfonts}

\usepackage{multirow}

\usepackage{hyperref}
\hypersetup{colorlinks,citecolor=blue}

\usepackage{placeins}
\newcommand{\bayseagal}{{\sc BaySeAGal}}           	
\newcommand{\nii}{{[\textup{N\,\textsc{\lowercase{II}}}]}}
\newcommand{\oiii}{{[\textup{O\,\textsc{\lowercase{III}}}]}}
\newcommand{\oii}{{[\textup{O\,\textsc{\lowercase{II}}}]}}

\newcommand{\Ha}{{$\text{H}\alpha$}}  
\newcommand{\Hb}{{$\text{H}\beta$}}

\newcommand{\reff}{$D_{\text{eff}}$}         
\usepackage{longtable}

\begin{document} 

\titlerunning{The impact of void-centric distance on galaxy evolution}
\title{The impact of void-centric distance on galaxy evolution}

\author{Ana M. Conrado \inst{\ref{inst:IAA}}
\and Rosa~M.~Gonz\'alez Delgado\inst{\ref{inst:IAA}}
\and Rub\'en~Garc\'ia-Benito\inst{\ref{inst:IAA}}
\and Gin\'es~Mart\'inez-Solaeche\inst{\ref{inst:IAA}}
\and Julio~E.~Rodr\'iguez-Mart\'in\inst{\ref{inst:IAA}}
\and Luis A.~D\'iaz-Garc\'ia\inst{\ref{inst:IAA}}
\and Mar\'ia~Argudo-Fern\'andez\inst{\ref{inst:UGR}, \ref{inst:CarlosI}}
\and Isabel~P\'erez\inst{\ref{inst:UGR}, \ref{inst:CarlosI}}
\and Gloria~Torres-R\'ios\inst{\ref{inst:UGR}}
}

\institute{Instituto de Astrof\'isica de Andaluc\'ia (CSIC), PO Box 3004, 18008 Granada, Spain \label{inst:IAA} 
\and Departamento de F\'isica Te\'orica y del Cosmos, Facultad de Ciencias (Edificio Mecenas), Universidad de Granada, E-18071 Granada, Spain \label{inst:UGR}
\and Instituto Carlos I de F\'isica Te\'orica y Computacional, Universidad de Granada, E-18071 Granada, Spain \label{inst:CarlosI}
}

\date{} 

\abstract{
   The large-scale environment in which a galaxy forms and evolves can affect its properties. Galaxies in cosmic voids tend to be of later type, bluer, less massive, and younger than galaxies living in denser environments. 
   However, the effect that the location within the void has on the galaxy properties and star formation histories (SFH) remains unclear. We address this question by analysing the galaxies of the Bright Galaxy Survey (BGS) of the DESI DR1 in the local Universe (z < 0.08). To know the relative distance of each galaxy with respect to their closest void centre (\reff), we cross-match this sample with the DESIVAST void catalogue. Then, we obtain their stellar population properties by convolving DESI spectra with the J-PAS filter system, which are then fitted with the parametric SED fitting algorithm \bayseagal. We find that, as we approach the centre of voids, galaxies tend to be less massive and have lower mass-weighted ages and metallicities, higher SFR and sSFR, and more extended SFHs, along with a higher fraction of star-forming (SF) galaxies. We find that the range of effect of the void reaches a relative void-centric distance of \reff\ $\sim1.4$, a distance beyond which the properties converge to the median values of the whole sample.
   These trends are also found when comparing galaxies in voids (\reff \ < 0.8) with a control sample of galaxies outside voids (\reff \ > 1.4) matched in stellar mass and redshift, in the mass range $9.1<\text{log }M_\star [\text{M}_\odot]<10.5$. However, the differences become negligible when we only consider the SF galaxies of both samples, selected based on their distance to the Star Formation Main Sequence (larger than 2$\sigma$ below the mean).
   These results evidence that galaxies that inhabit cosmic voids have a slower evolution, remaining in a stage of star formation for longer, an effect that gradually disappears as they approach filaments. Our results suggest that the main effect translates into a higher fraction of SF galaxies in voids. 
}
 
   \maketitle

\section{Introduction} \label{Section: introduction}

Galaxies in the universe are distributed in a web-like structure, formed by dense clusters, sheet-like walls, thread-like filaments, and large, almost empty voids. The location in which galaxies have evolved within this Cosmic Web has been shown to have an impact on their present properties. Galaxies in denser environments, such as groups and clusters, tend to be redder and more elliptical, and are in a more passive stage than galaxies in the field \citep{Dressler1980,Balogh2004}. These tendencies have been shown to correlate with the distance to the centre of the cluster, being stronger the closer they are to the centre \citep{Haines2015}. These trends have been shown to hold at z < 1.

On the opposite side of the environmental density spectrum, galaxies in voids have been found to be, on average, fainter and less massive \citep{Moorman2015}, bluer and with more late-type morphologies \citep{Rojas2004,Kreckel2011,Hoyle2012}, and slower in their mass assembly than galaxies in higher density environments \citep{Dominguez-Gomez2023a,Conrado2024}. However, there are still many unknowns regarding the influence that the void environment has on the evolution of galaxies.

One of these open questions includes whether there is a change in the star formation rate (SFR) or specific star formation rate (sSFR, which is the SFR divided by the stellar mass) within the void environment. We find contradictory results in the literature; some works find an enhancement in the SFR of the void galaxies at fixed stellar mass \citep{Moorman2016, Florez2021, Parente2024, Conrado2024, Conrado2026}, while others do not find any difference \citep{Ricciardelli2014, Dominguez-gomez2022, Rosas-Guevara2022}. All these studies use different data sets and analysis techniques, including observations and simulations of galaxies in the nearby Universe (z < 0.12).

Given that voids appear to have an effect on galaxy evolution opposite to that of clusters, we can then ask whether there is a trend of the evolutionary properties with the distance to the centre of the voids, as it happens in clusters. Results using simulated data \citep{Habouzit2020, Rosas-Guevara2022} show that, as we go farther from the centre of the void, there is a lower fraction of SF galaxies, as well as an increase in the stellar mass and a decrease in the sSFR. Observational studies confirm these results \citep{Ricciardelli2017,Rodriguez-Medrano2023}. Finally, a recent study addressed the dependence of morphological type with void-centric distance \citep{Argudo-Fernandez2024}, in which no trend was found.

To assess the dependence of the evolutionary properties of galaxies with the physical void-centric distance, we need a large galaxy sample, large enough to cover the large-scale structure (LSS) and the different galaxy populations as complete as possible. Galaxy redshift surveys have made it possible to trace and understand the large-scale matter distribution, and their evolutionary properties traced through spectroscopy measurements have been key to understand the galaxy populations in the Universe and the mechanisms that operate on them. Examples of such surveys are the CfA Redshift Survey \citep{Huchra1983}, the 2dF Galaxy Redshift Survey \citep[2dFGRS,][]{Colless2001}, and the Sloan Digital Sky Survey \citep[SDSS,][]{York2000}.

The Dark Energy Spectroscopic Instrument \citep[DESI,][]{DESI2022} was built with the purpose of expanding that knowledge, aiming to observe around 40 million galaxies and quasars in the redshift range $0<z<4$, covering over one third of the night sky \citep{DESI2016a, DESI2016b}. One of its main goals is to map and study the LSS by observing galaxies living in every large-scale environment, making it the perfect dataset to investigate the influence that the environment has on their evolution. Compared to SDSS, the larger depth of the DESI observations allows tracing voids over larger intervals of cosmic time, and to observe fainter and less massive galaxies, a population expected to be dominant in cosmic voids.

In this work, we aim to study the influence of the void environment on the properties of galaxies (such as the star formation histories, SFR, and sSFR), using the data from the DESI DR1 \citep{DESIDR12026} for the first time. Our final goal is to determine if the low density environment plays a relevant role in the evolution of galaxies, and its dependence on the location of a galaxy within its void.

This paper is organised as follows. Sect. \ref{Section: sample} describes the sample. In Sect. \ref{Section: method}, we explain our methodology to analyse DESI spectra, to obtain the results presented in Sect. \ref{Section: results}. These results are discussed in Sect. \ref{Section: discussion}, and the summary and conclusions are in Sect. \ref{Section: conclusions}. The masses calculated in this work were scaled according to a Chabrier initial mass function (IMF). Throughout this work, we assume a flat Lambda cold dark matter ($\Lambda$CDM) cosmology with $\Omega_M=0.315$ and $H_0=67.4$ km s$^{-1}$ Mpc$^{-1}$ \citep{Planck2020}.

\section{DESI survey and sample selection} \label{Section: sample}

\subsection{DESI data}

DESI is a multiobject spectroscopic survey operating at the Mayall $4$-meter telescope in Kitt Peak National Observatory \citep{DESI2022}. During $5$ years of operation, it aims to obtain spectroscopic measurements of $36$ million galaxies and $3$ million quasars across $14000$ deg$^2$, with the goal of exploring the nature of dark energy. It will provide ten times more spectra than SDSS, increasing the depth of previous large-area spectroscopic surveys \citep{DESI2024a, DESIDR12026}. DESI can observe $5000$ objects simultaneously, using $10$ petals of $500$ fibres within an $8$ deg$^2$ FoV. The fibres deliver light to $10$ spectrographs with three cameras, which cover the wavelength ranges $3600 - 5800$ \AA\ (blue, B), $5760 - 7620$ \AA\ (red, R), and $7520 - 9824$ \AA\ (infrared, Z). Once joined together, DESI spectra cover a range of $3600 - 9800$ \AA\ with a resolution of $R=2000-5500$ and steps of $\Delta \lambda=0.8$ \AA \ (a grid common to the three cameras and the resulting glued spectra, \citealt{Guy2023}).

DESI started operating in December $2020$. After five years of operation, the First Data Release\footnote{\url{https://data.desi.lbl.gov/doc/releases/dr1/}} \citep[DR1;][]{DESIDR12026} was published in March 2025. DESI targets are divided into four surveys with different scientific goals. We use data from the Bright Galaxy Survey (BGS), a magnitude-limited sample of $\sim14$ million galaxies with median $z\sim0.2$. The limiting magnitudes of the BGS are $m_r=19.5$ for the "bright" sample and 20.175 for the "faint".

\subsection{DESIVAST void survey}

To obtain the sample of galaxies in voids in the DESI survey, we cross-matched our sample with the DESIVAST void survey \citep{Rincon2025}. In this study, the DESI DR1 Bright Galaxy Survey is analysed with two void-finding algorithms: the sphere-growing algorithm VoidFinder \citep{El-Ad1997, Hoyle2002} and the watershed algorithm ZOBOV \citep[here V$^2$;][]{Neyrinck2008}, until $z\sim0.24$.

VoidFinder uses a volume-limited galaxy sample and separates it into clustered "wall" and isolated "field" regions, based on the distance to the third-nearest neighbour. After determining field galaxies, these are removed from the sample, leaving "hole" regions in which the voids are constructed by growing spheres in the empty cells until they are bordered by four wall galaxies. The largest spheres that do not overlap with other larger sphere are the "maximal spheres", identified as individual voids. They are then merged with any remaining smaller spheres that overlap with them in at least 50\% of their volume. This results in complex void shapes.

Voids detected with VoidFinder correspond to dynamically distinct regions with low shell-crossing numbers (the number of dimensions under gravitational collapse, \citealt{Veyrat2023}), while V$^2$ is known to include wall features inside the detected voids and combine dynamically distinct void regions in the same void (neighbouring regions in expansion and collapse in different axes could be assigned to the same broad void). Given the nature of our study, focused on the properties of void galaxies, we want our sample to be as pure as possible, and therefore we will use the VoidFinder catalogue to define the void regions in the DESI DR1 sample. 

In VoidFinder, the voids are defined as a superposition of spheres (or "holes"), resembling the shape of popcorn. For a visualization of the shape of the voids detected with this method, see  Figs. 4, 5, and 6 of \citet{Rincon2025}. We remove galaxies that are close to the edge of the survey, since their association to any LSS environment is uncertain.

\subsection{Sample selection}

\begin{figure}
\centering
\includegraphics[width=0.45\textwidth]{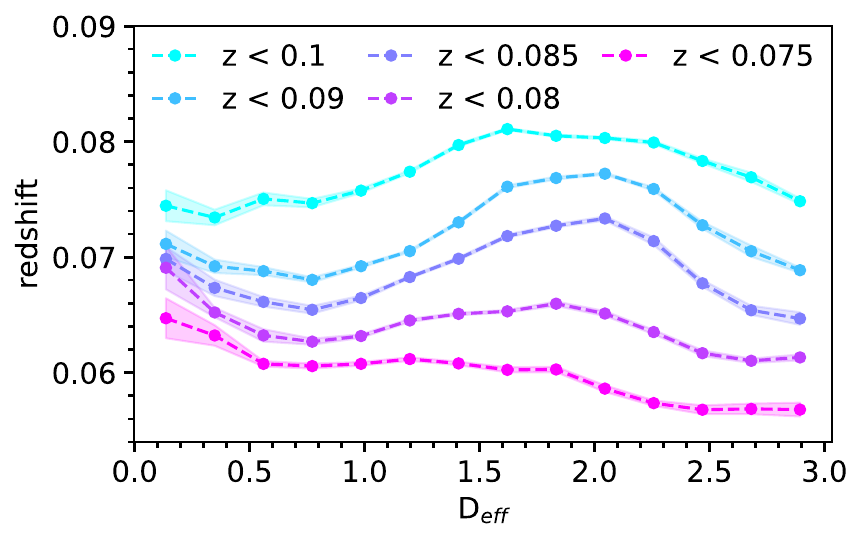}
\caption{Median redshift in bins of effective radial distance, for different upper cuts in redshift. A lower redshift cut is set at $z > 0.035$. The shaded area marks the uncertainty, calculated by bootstrapping.}
\label{fig:reshift_Reff}
\end{figure}

Our initial sample consists of all the targets of the DESI DR1 BGS, including science verification (SV) of the bright programs. We remove targets with uncertain redshift measurements (with \texttt{ZWARN $\neq0$}), keeping only those with \texttt{SPECTYPE = GALAXY}. Additionally, we remove all the galaxies that are not included in the Legacy Survey \citep{Dey2019}. 

We cut in magnitude in the $r$ band, keeping those galaxies with $m_r<19.5$, i.e. the limiting magnitude for BRIGHT galaxies in the BGS \citep{Ruiz-Macias2020}. We also make a cut in redshift, with the limits chosen so that the variation in $z$ does not influence the analysis of the results. For this, we must first obtain a quantitative measurement of the location of each galaxy with respect to the void structure.

For each galaxy, we define a dimensionless radial position with respect to the nearest void, \reff, which quantifies its location relative to the void centre. This parameter is computed as the co-moving 3D distance between each galaxy and the void centre, normalised by the radius of said void (the radius of the maximal hole, i.e. the largest sphere of the void). With this measurement, we parametrise the void-centric distance.

We aim to isolate the effect of void-centric distance as clean as possible. Since a galaxy's properties vary with redshift \citep{Genel2014,Speagle2014,Diaz-Garcia2019,Popesso2023}, we constrain our analysis to a narrow redshift range. We select the $z$ limits based on the distribution of median redshift in bins of effective radial distance. We find that the redshift at which the distribution becomes flatter is $0.035<z<0.08$. This upper redshift threshold set the completeness limit at $M_\star>10^{9.5}$ M$_\odot$ for the DESI BGS \citep{Hahn2024}. Fig. \ref{fig:reshift_Reff} shows the median redshift as a function of \reff, for different upper limits in z. One can notice a slight increase in z as \reff\ decreases ($\Delta z=0.006$). We do not observe this variation to affect the results, as seen in Sect. \ref{Section: results}: we find opposite trends to the ones driven by the Malmquist bias. Finally, we define void galaxies as those with \reff\ < $0.8$, to ensure that they lie within the void interior. This number is chosen to maximise the number of void galaxies while conserving the purity of the sample, and have been set as threshold in similar studies \citep{Perez2024}.

Lastly, we want to remove sources that may have significant contribution to the spectral continuum, contaminating the stellar features,
such as the case of Seyfert I galaxies \citep{Khachikian1971,Khachikian1974,Osterbrock1978}. Seyfert I spectra exhibit broad emission lines with a significant contribution to the optical continuum. Spectra dominated by AGN emission can generally not be used to obtain stellar population properties, and trying to fit it with spectral synthesis would lead to wrong conclusions \citep{Cardoso2017}. To identify such sources, we use the AGN/Galaxy Classification Value-Added catalogue of Juneau et al. (in prep.). This catalogue compiles a number of AGN diagnostics applied to the targets of the DESI DR1, for a meticulous categorisation of the AGN sources. We use the "\texttt{BROAD\_LINE}" diagnosis, true if the FWHM of \Ha, \Hb, {\textup{Mg\,\textsc{\lowercase{II}}}}$_{2796,2803}$, or {\textup{C\,\textsc{\lowercase{IV}}}}$_{1549}$ exceeds $1200$ km/s. We remove $1533$ Seyfert I from the sample. The excluded objects (which represent $\sim1$\% of the final sample) do not follow any environmental dependence.

\begin{figure}
\centering
\includegraphics[width=0.45\textwidth]{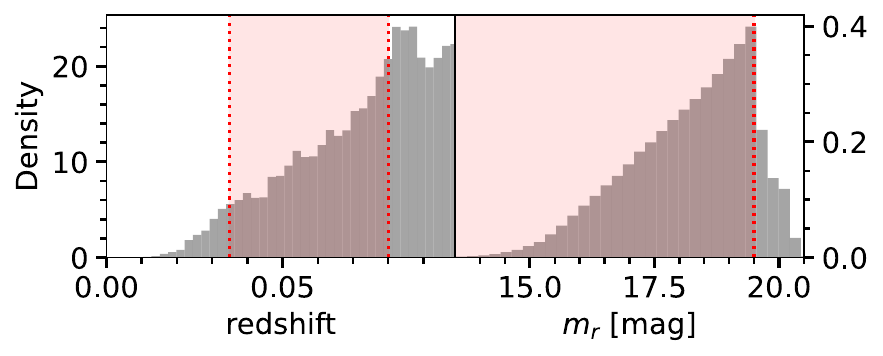}
\caption{Histograms of the redshift (left) and the magnitude in the $r$ band (right) of the DESI DR1 BGS sample. Galaxies in the red areas are those analysed in this work.}
\label{fig:mr_z_hist}
\end{figure}

This leaves $153766$ galaxies that are far from the edges of the survey, which we analyse with the methodology described in Sect. \ref{Section: method}. Fig. \ref{fig:mr_z_hist} shows the distributions of apparent magnitude in the $r$ band ($m_r$) and redshift for the DESI DR1 BGS. Galaxies lying within the marked areas are the ones to be analysed. 

Additionally, we remove $933$ galaxies after inspecting their observed spectra, as they are of poor quality. This rejection is performed a posteriori, following an assessment of the fit quality. Once the underestimation of the errors has been corrected (see Appendix \ref{app: error scale}), the $\chi^2$ becomes a reliable tracer of the goodness of fit. We therefore exclude galaxies with $\chi^2>2.5$. This criterion is not applied to galaxies with $m_{r,\text{spectra}}<16.5$, since their errors are not corrected as a function of to their spectral magnitude.

Lastly, we found a considerable number of faint galaxies whose spectra contain numerous negative fluxes. This resulted in unreliable synthetic photometry, with small $\chi^2$ values due to sufficiently large errors. Even if the magnitude of the errors can accommodate a physically sensible fit, such a fit would not reflect the true properties of the source, potentially leading to incorrect conclusions. We therefore remove all galaxies that have negative fluxes in at least $20$\% of their spectral wavelengths. This cut removes $3149$ sources, which leaves the fraction of void galaxies in the sample unchanged.

\begin{figure}
\centering
\includegraphics[width=0.45\textwidth]{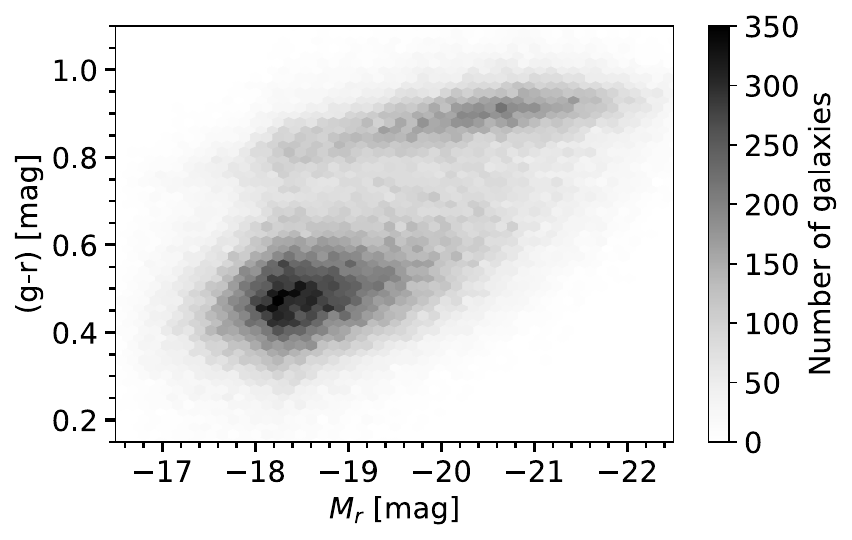}
\caption{Color-magnitude diagram of the selected sample, calculated using the photometric measurements of the legacy survey.}
\label{fig:color-mag}
\end{figure}

The final sample then consists of $149624$ galaxies, $3974$ of which are located within voids. The distribution of galaxies in the colour-magnitude diagram is shown in Fig. \ref{fig:color-mag}. In it, we can clearly see the blue cloud, located below $(g-r)$ $\sim0.7$ mag and populating the brighter end of the diagram around $M_r\sim-18.4$ mag. The red sequence appears above, covering an absolute magnitude range of $-18<M_r<-22$, and colours between $0.8<(g-r)<1$.

\section{Stellar population analysis} \label{Section: method}

In this section, we explain the procedure to obtain the stellar population properties of our galaxy sample. First, we translate the DESI spectra into synthetic photometry by convolving them with the J-PAS filter system. Then, we fit them with the parametric SED fitting code \bayseagal \ (see Sect. \ref{Subsection: bayseagal}).

\subsection{Synthetic photometry}

\begin{figure}
\centering
\includegraphics[width=0.45\textwidth]{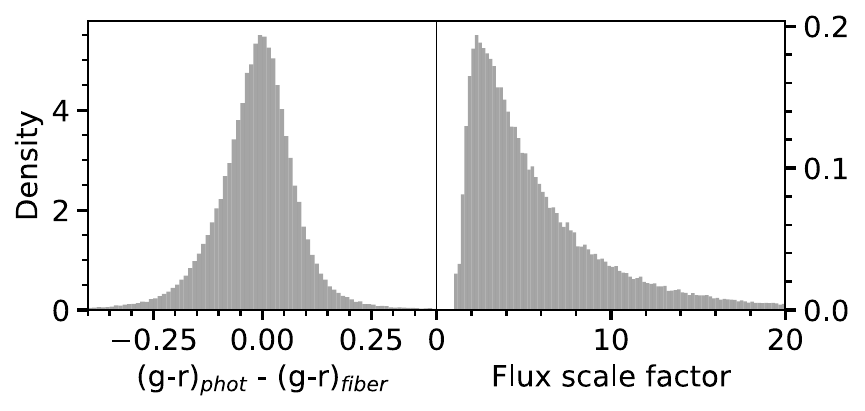}
\caption{\textit{Left:} histogram of the difference of the $(g-r)$ color calculated with the photometric fluxes and the ones convolved with the spectral fibres. \textit{Right:} histogram of the scale factor used for each galaxy to apply the aperture correction in the spectra.}
\label{fig:aper_corr_hist}
\end{figure}

We obtain the physical properties of our sample of galaxies using stellar population synthesis fitting. The continuum signal-to-noise ratio (S/N) of many targets is low, so to make the most out of the data we translate the spectra into synthetic photometric filters. To do so, we make use of the J-PAS photometric system \citep{Benitez2014}, which consists of 56 filters: 54 narrow-band filters evenly spaced every $\sim100$ \AA\ in the range 3780 to 9100 \AA, plus two mid-band filters centred at 3479 \AA\ and 9316 \AA. This system is analogous to a spectral resolution of $R\sim60$. The adequacy of this system for retrieving stellar population properties has already been proven (\citealt{Gonzalez-Delgado2021,Rodriguez-Martin2022,Diaz-Garcia2024}; in prep.). 

Before the convolution, we apply an aperture correction, scaling the fibre spectra in the $r$ band with the total flux in the same band of the whole galaxy measured by the photometric DESI legacy survey.  In the cases where the flux from the fibre is larger than the photometric flux, we leave the fibre spectra as it is. Using this method, we assume that the light collected by the fibre is proportional to the total light of the galaxy, with no change in colour inside and outside the fibre. To check it, we compare the $(g-r)$ colour using the photometric fluxes from the legacy survey and the ones convolved with the spectral fibres. The histogram with the difference of these colours for each galaxy can be seen in the first panel of Fig. \ref{fig:aper_corr_hist}. We can see that the distribution of values is centred very close to zero (with a median value of $-0.01$), which means that, by scaling our spectra using this method, we are not introducing any colour bias. The right panel of the same figure shows the histogram of the values used to scale the spectra. After this step, we apply a galactic extinction correction \citep{ODonnell1994} and then calculate the synthetic photometry. The errors at each photometric wavelength are calculated via error propagation of the expression used to calculate the photometric fluxes. They are then multiplied by a scaling factor to avoid underestimation. The procedure is explained in Appendix \ref{app: error scale}.

\begin{figure}
\centering
\includegraphics[width=0.45\textwidth]{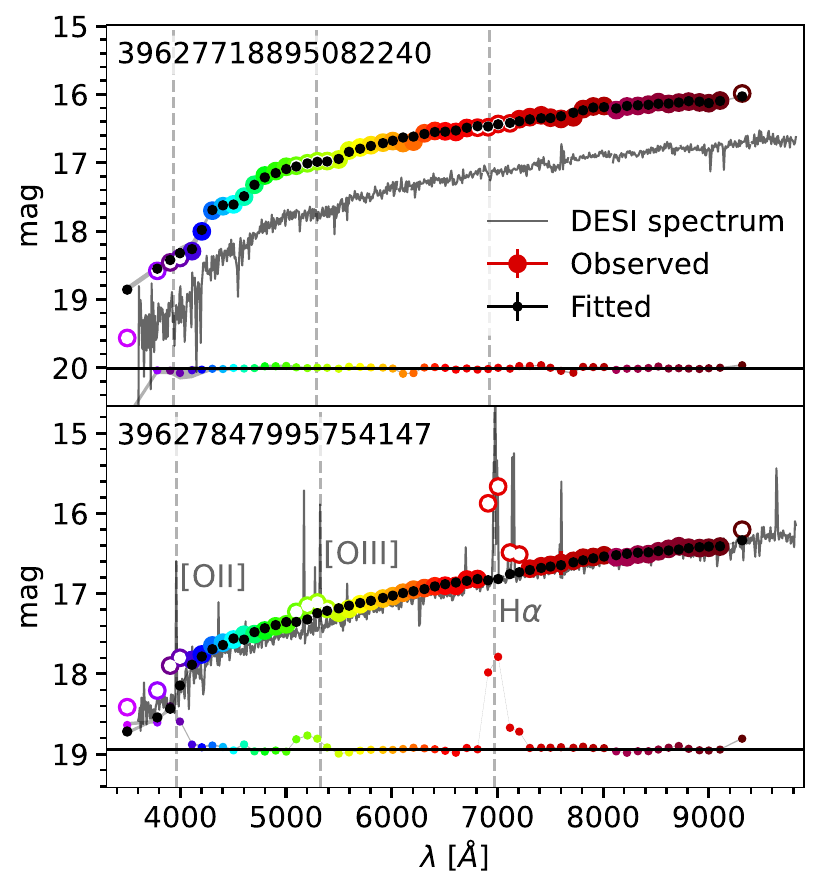}
\caption{DESI spectra (before aperture and galactic extinction correction, in grey), J-PAS like synthetic photometry (coloured dots), and best model fitted by \bayseagal\ (black dots) for two example galaxies. Grey bands around the fitted photometry shows the magnitudes of the mean model $\pm$ one $\sigma$ uncertainty level. Empty coloured dots are masked during the fitting. The differences between the convolved and best model fitted magnitudes are plotted as small coloured points around the black bottom line. The dashed vertical lines mark the location where there could be [\ion{O}{II}] [\ion{O}{III}], and H$\alpha$ emission lines, at the redshift of each galaxy. The DESI target ID of the analysed spectra is shown at the top left corner of each panel.}
\label{fig:example_fit}
\end{figure}

\subsection{\bayseagal} \label{Subsection: bayseagal}

Once we have our corrected synthetic photometry for each galaxy in our sample, we fit it with the Bayesian SED fitting algorithm \bayseagal\ \citep{Gonzalez-Delgado2021}. \bayseagal\ uses a Markov chain Monte Carlo (MCMC) approach to explore the parameter space, allowing us to obtain the best fit, as well as a measurement of its uncertainty derived from the posterior probability density function. It is a parametric SED fitting code, which assumes a $\tau$-delayed model for the star formation history (SFH) as a function of look-back time $t$:

\begin{equation}
   \text{SFR}(t)\sim \frac{t_0-t}{\tau^2}e^{-(t_0-t)/\tau}. \label{eq: SFH}
\end{equation}

\begin{figure}
\centering
\includegraphics[width=0.45\textwidth]{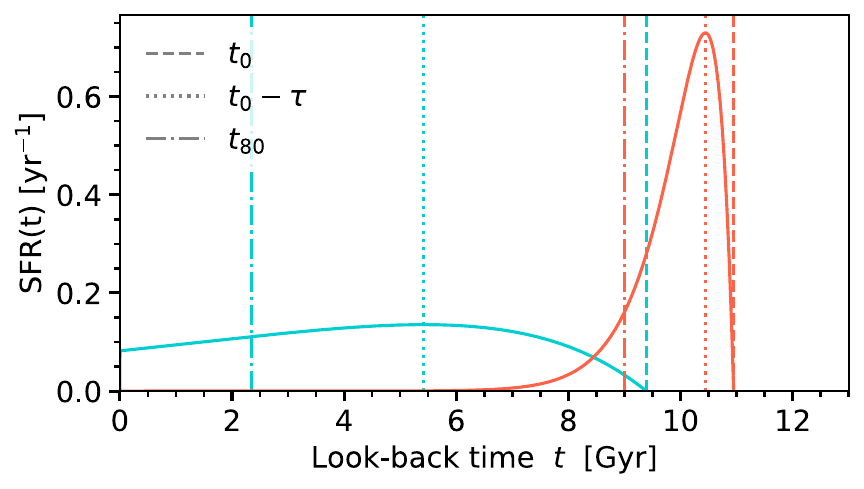}
\caption{Normalised SFH for two example galaxies, parametrised with a $\tau$-delayed model (eq. \ref{eq: SFH}). For each galaxy, vertical lines mark $t_0$ (dotted), the time at which the SFH began, $t_0-\tau$ (dashed), which corresponds to the peak of SFR, and $t_{80}$ (dash-dotted), the time at which the galaxy assembled 80\% of its mass.}
\label{fig:example_SFH}
\end{figure}

This definition of SFH leaves two free parameters: $\tau$, which determines how extended the SFH is (lower values correspond to a more instantaneous SFH), and $t_0$, which defines the time at which the star formation began. $\tau$ can serve as a way to have a numeric estimate of the shape of the SFH, and thus assess the evolutionary history of a galaxy. However, there can be a degeneracy with $t_0$. Instead, we use the parameter $\tau/t_0$, which is more robust and can be interpreted in the same way as the $\tau$. Figure \ref{fig:example_SFH} shows the SFH of two example galaxies, parametrised with this model. During the fitting process, the stellar metallicity ($Z_\star$) and the dust attenuation parameter ($A_V$) are modelled simultaneously. 

For the fit, we use the latest version of the \citet{BruzualCharlot2003} SSPs \citep{Plat2019}, with a \citet{Chabrier2003} initial mass function (IMF). We mask the wavelengths corresponding to nebular emission lines (\Ha, \nii$_{6584,6548}$, \oiii$_{5007,4959}$, \Hb, and \oii$_{3727}$), and assume the attenuation law proposed by \citet{Calzetti2000}, which we apply as a single foreground screen with a fixed ratio of $R_V=3.1$, the average value for the Milky Way.

Fig. \ref{fig:example_fit} shows the spectra, synthetic J-PAS-like photometry, and the best model fit for two example DESI galaxies, with and without emission lines.

The current SFR can be derived from Eq. \ref{eq: SFH} by assuming $t=0$. The sSFR can be easily calculated by dividing the SFR by the total stellar mass for each galaxy. From the SFH, we can also compute the mass-weighted ages, $\langle$log t$\rangle_M$, and assembly times. This last parameter corresponds to the cosmic time at which a galaxy has assembled a certain fraction of its total mass. We calculate the t$_{80}$ (the look-back time at which $80$\% of the total $M_\star$ was formed) as an alternative measurement to quantify the shape of the SFH: a younger t$_{80}$ can be interpreted as a more recent mass assembly, and therefore a more delayed SFH. We expect the t$_{80}$ parameter to be more sensitive to recent changes than $\tau/$t$_0$.

\section{Results} \label{Section: results}

This section contains the bulk of the results obtained in this work. First, we analyse the distribution of the resulting properties of our galaxy sample (in Sect. \ref{Subsection: SPP}) and of products such as the fraction of SF galaxies (Sect. \ref{Section:SF fraction}). Then, we analyse these properties as a function of void-centric distance \reff, to assess the effect that the void environment has on them, and to have a qualitative measure of its range of effect (the void-centric distance until which galaxy properties are affected by the void environment, Sect. \ref{section: results reff}). Lastly, we compare the properties of galaxies in voids with galaxies in other environments, characterised as a function of their \reff, building control samples matched in redshift and stellar mass (Sect. \ref{Section: comp void walls}). Median values and uncertainties are calculated using bootstrapping. This method consists of creating alternative versions of a sample of values by replacement. The error is calculated via a Monte Carlo approximation of the variance. The number of bootstrap samples $N$ should be large enough for this approximation to hold. Here, we choose $N = 1000$. This method is used to calculate reliable uncertainties for non-smooth or non-linear statistics, such as the median.

\subsection{Galaxy properties} \label{Subsection: SPP}

\begin{figure*}
\centering
\includegraphics[width=\textwidth]{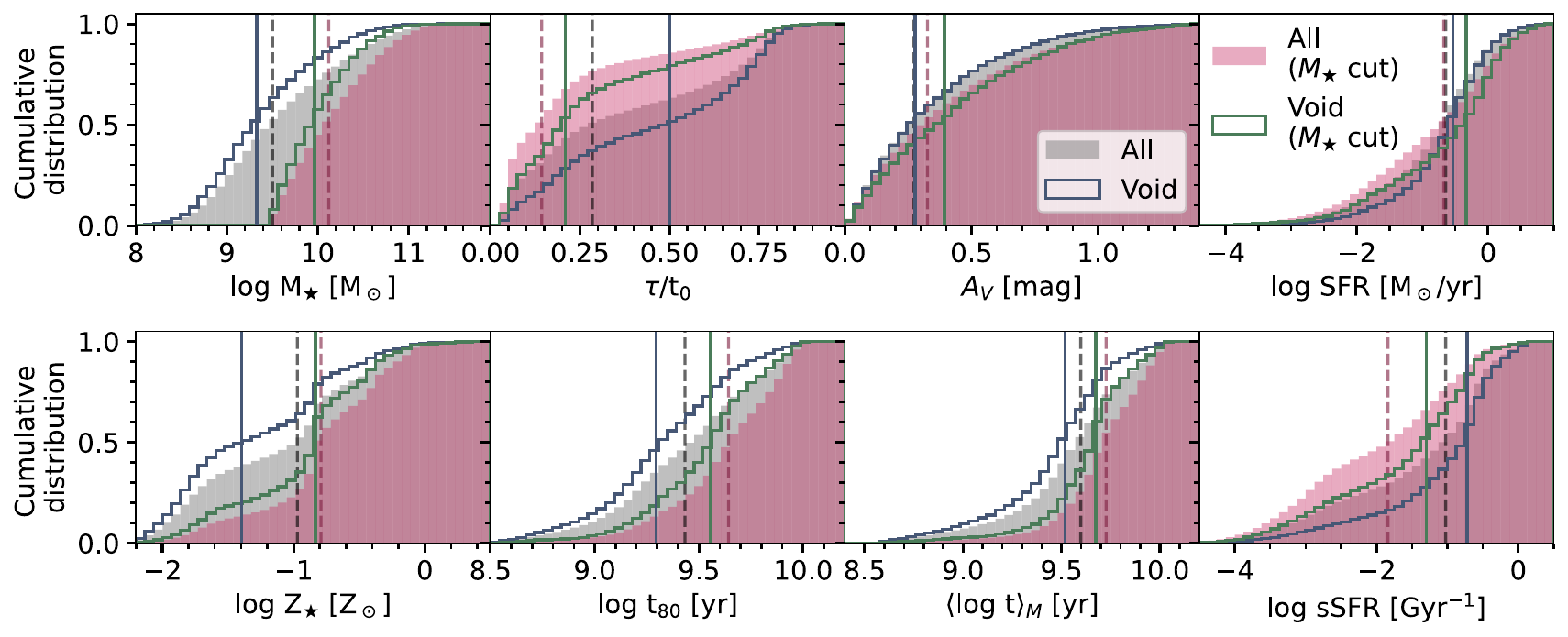}
\caption{Histograms of the cumulative distribution of the properties analysed in this study. From left to right, stellar mass, $\tau/t_0$, extinction, SFR, stellar metallicity, t$_{80}$,  mass-weighted age ($\langle$log t$\rangle_M$), and sSFR. The filled histograms (grey and pink) illustrates the distribution of all the galaxies in our sample, regardless of their environmental classification, while the solid lines correspond to the distribution of void galaxies, selected as those with \reff\ < $0.8$. For each environmental sample, we show the total distribution and a selection cut in mass ($M_\star > 10^{9.5}$ M$_\odot$), where the samples are complete. The vertical lines mark the median values of the distributions (dashed grey or violet for all, solid blue or green for voids).} 
\label{fig:hist_prop_all}
\end{figure*}

We first characterise the properties we aim to analyse in the context of the void environment: stellar mass, $\tau/$t$_0$, $A_V$, SFR, stellar metallicity, t$_{80}$, ages, and sSFR. We analyse different samples: the full sample and the void galaxies (defined as those with \reff\ < $0.8$), and complete samples (full and void) after a mass cut $M_\star>10^{9.5}$ M$_\odot$ \citep{Hahn2024}. We find the distributions of the galaxies outside voids (\reff\ > $1$) to be almost exactly the same as those of the whole sample.

Fig. \ref{fig:hist_prop_all} shows the cumulative histograms of the distributions of each sample. To quantify the statistical significance of the differences between the distributions, we perform a Kolmogorov-Smirnov (K-S) test for each property analysed. If the resulting p-value is < $0.05$, we can state that the differences are statistically significant. In order to take the uncertainties of each measure into account, we compute a Monte Carlo two-sample K-S test: we take as p-value the median of the result from applying a K-S tests to $N$ versions of the distributions, perturbed according to their corresponding uncertainties. We select $N = 1000$. The median values of each sample, and the p-values of K-S test performed between environmental samples, can be found in Table \ref{table:median_pval}.

\begin{table*}[]
\centering
\caption{Median value of the galaxy properties of the full and void samples (with and without cut in $M_\star$), calculated by bootstrapping, and p-value of their Monte Carlo K-S test ($N = 1000$).}
\begin{tabular}{c|cccccc}
 & All & Void & p-value & All ($M_\star$ cut) & Void ($M_\star$ cut) & p-value ($M_\star$ cut) \\ \hline 
log M$_\bigstar$ [M$_\odot$] & $9.50\pm 0.00$ & $9.33\pm 0.01$ & $<0.005$  & $10.12\pm 0.00$ & $9.96\pm 0.02$ & $<0.005$ \\ 
$\tau$/t$_0$ & $0.28\pm 0.00$ & $0.50\pm 0.01$ & $<0.005$  & $0.14\pm 0.00$ & $0.21\pm 0.00$ & $<0.005$ \\ 
$A_V$ [mag] & $0.27\pm 0.00$ & $0.28\pm 0.01$ & 0.25  & $0.33\pm 0.00$ & $0.39\pm 0.01$ & $<0.005$ \\ 
log SFR [M$_\odot$/yr] & $-0.65\pm 0.00$ & $-0.54\pm 0.01$ & $<0.005$  & $-0.68\pm 0.01$ & $-0.33\pm 0.03$ & $<0.005$ \\ 
log Z$_\bigstar$ [Z$_\odot$] & $-0.97\pm 0.00$ & $-1.40\pm 0.03$ & $<0.005$  & $-0.79\pm 0.00$ & $-0.83\pm 0.00$ & $<0.005$ \\ 
log t$_{80}$ [yr] & $9.43\pm 0.00$ & $9.29\pm 0.01$ & $<0.005$  & $9.64\pm 0.00$ & $9.56\pm 0.01$ & $<0.005$ \\ 
$\langle$log t$\rangle_M$ [yr] & $9.60\pm 0.00$ & $9.52\pm 0.00$ & $<0.005$  & $9.73\pm 0.00$ & $9.67\pm 0.00$ & $<0.005$ \\ 
log sSFR [Gyr$^{-1}$] & $-1.02\pm 0.00$ & $-0.72\pm 0.01$ & $<0.005$  & $-1.84\pm 0.01$ & $-1.30\pm 0.03$ & $<0.005$ \\ 
\end{tabular}
\label{table:median_pval}
\end{table*}

We find that galaxies in voids tend to have lower stellar masses than those of the full sample. For the samples that are not cut in mass, the values range between $10^{7.8}-10^{12} \ \text{M}_\odot$. A median value of $M_\star=10^{9.5}$ M$_\odot$ for the whole sample is indicative of the adequacy of our sample to trace lower mass galaxies than previous large redshift surveys. For the $\tau/t_0$, we find larger values for the void galaxies, with the greatest separation between the median values in the mass-uncut samples. This is evidence of more extended SFHs in void galaxies. The $A_V$ distributions shows different median values only for the complete samples. In the case of the full sample, both environmental distributions are almost identical. The extinction lies between $0$ and $2$ mag. In the case of the SFR, we find very similar values comparing the cut and uncut full samples, which show lower values than those found for the void galaxy samples. 

The metallicity ranges between $-2.2$ and $0.5$ dex. We see a large difference between the median value of the two distributions in the case of the mass-uncut samples. These differences almost disappear when considering the complete samples. The distributions of t$_{80}$ span a range of $\sim2$ dex.
We can see that the differences between the samples follow a similar trend to that of $\tau/t_0$, with lower values of t$_{80}$ in the void galaxy sample (which corresponds to later mass assembly). For the mass-weighted ages, the distributions of the void galaxies have a tendency towards younger ages. Regarding the sSFR, as for the SFR, void galaxies tend to show higher sSFR. In this case, we see larger differences between samples, which are found as well between the full samples.

From the results of the K-S test, we can see that the differences between environmental samples are statistically significant for all galaxy properties (p < 0.05), both for the mass-cut and mass-uncut samples. The only exception is the $A_V$. However, the comparison between the mass-complete samples returns p < 0.05, which is evidence of statistical significance.

\subsection{Identification of star-forming and passive galaxies} \label{Section:SF fraction}

With the measurements of the $M_\star$ and SFR, we can calculate the fraction of SF and passive galaxies using the criterion of \citet{Bluck2016}. To do so, we calculate the distance of each galaxy to the star formation main sequence (SFMS; \citealt{Noeske2007}). To obtain a parametrisation of the SFMS that adjusts to our data, we fit the SF galaxies with a Theil--Sen regressor \citep{Theil1950, Sen1968} in the mass range $8.5 < \log(M_\star/\text{M}_\odot)<9.8$. These galaxies were selected using the BPT diagram \citep{Baldwin1981}, with the emission line measurements from the Stellar Mass and Emission Line Value Added Catalogue of \citet{Zou2024}. Galaxies below the \citet{Kauffmann2003} demarcation line are those selected for the fit. The resultant SFMS, obtained from the \bayseagal\  outputs, is log SFR [M$_\odot$/yr] = $0.65$ log $M_\star$ [M$_\odot] - 6.40$.

\begin{figure}
\centering
\includegraphics[width=0.45\textwidth]{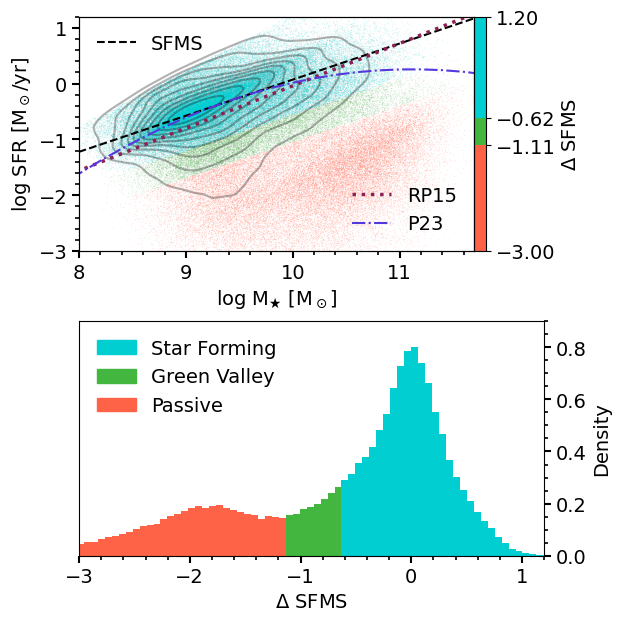}
\caption{\textit{Top:} distribution of the SFR against stellar mass for the whole sample, coloured depending on the distance to the SFMS ($\Delta$SFMS), which is calculated from the data and shown with a dashed line. The grey contours mark the distribution of SF galaxies classified using the BPT diagram. The dotted and dash-dotted lines represent the SFMS parametrised in \citet{Renzini_Peng2015} and \citet[][ $t=13$ Gyr]{Popesso2023}, respectively. \textit{Bottom:} Distribution of the $\Delta$SFMS, separated into three populations following a similar approach to \citet{Bluck2016}.}
\label{fig:SFMS_fractions}
\end{figure}

The top panel of Fig. \ref{fig:SFMS_fractions} shows the distribution of the SFR against $M_\star$ for our sample. The distribution is coloured according to $\Delta$SFMS, which is the vertical distance between the SFR of a given galaxy and the SFMS, in logarithmic scale. The dashed line defines the SFMS that resulted from fitting the SF galaxies of our sample. We can see that most of the galaxies lie in the SF region, with a less populated cloud below the SFMS at high masses (between $10^{10.2}$ and $10^{11}$  M$_\odot$). 

This distance exhibits a bimodal distribution (bottom panel of Fig. \ref{fig:SFMS_fractions}), whose limits allow us to distinguish galaxies that lie close to the SFMS (star-forming) from those far below it (passive). The limits are calculated based on a Gaussian fit of the SF distribution, the same sample used to calculate the SFMS. The Gaussian parameters are $\mu=0.04$ and $\sigma=0.33$. We define the SF limit as $\mu-2\sigma$, which encloses $98\%$ of the SF distribution. For the passive galaxies, we set the limit as $\mu-3.5\sigma$. 
These values correspond to $\Delta\text{SFMS}_\text{SF}>-0.62$ dex and $\Delta\text{SFMS}_\text{passive}<-1.11$ dex. The fraction of SF and passive galaxies is then obtained by dividing the number of galaxies in each category (93594 and 41567 for the full sample, and 33036 and 33835 for the mass-cut sample, for SF and passive galaxies, respectively) by the total number of objects.

Given the completeness bias in the low-mass end of our sample, we expect the calculated SF fraction to be overestimated (and therefore the passive fraction to be underestimated) for the entire stellar mass range, as many low-mass red galaxies will not be detected. However, we leave the calculated fractions as they are, given the comparative nature of our study and the importance of the low-mass population in cosmic voids.

\subsection{Dependence of evolutionary properties on \reff} \label{section: results reff}

To check how galaxy properties depend on the location within the void, we analyse them as a function of the normalised distance to their closest void. Galaxies with \reff\ $>1$ inhabit different large-scale environments: filaments, walls, or clusters, and can also include a few void galaxies outside the maximal sphere. The properties in this range are dominated by galaxies in environments close to mean density of the Universe (filaments and walls), which compose the largest fraction of mass in the Universe \citep{Cautun2014}.

\begin{figure*}
\centering
\includegraphics[width=\textwidth]{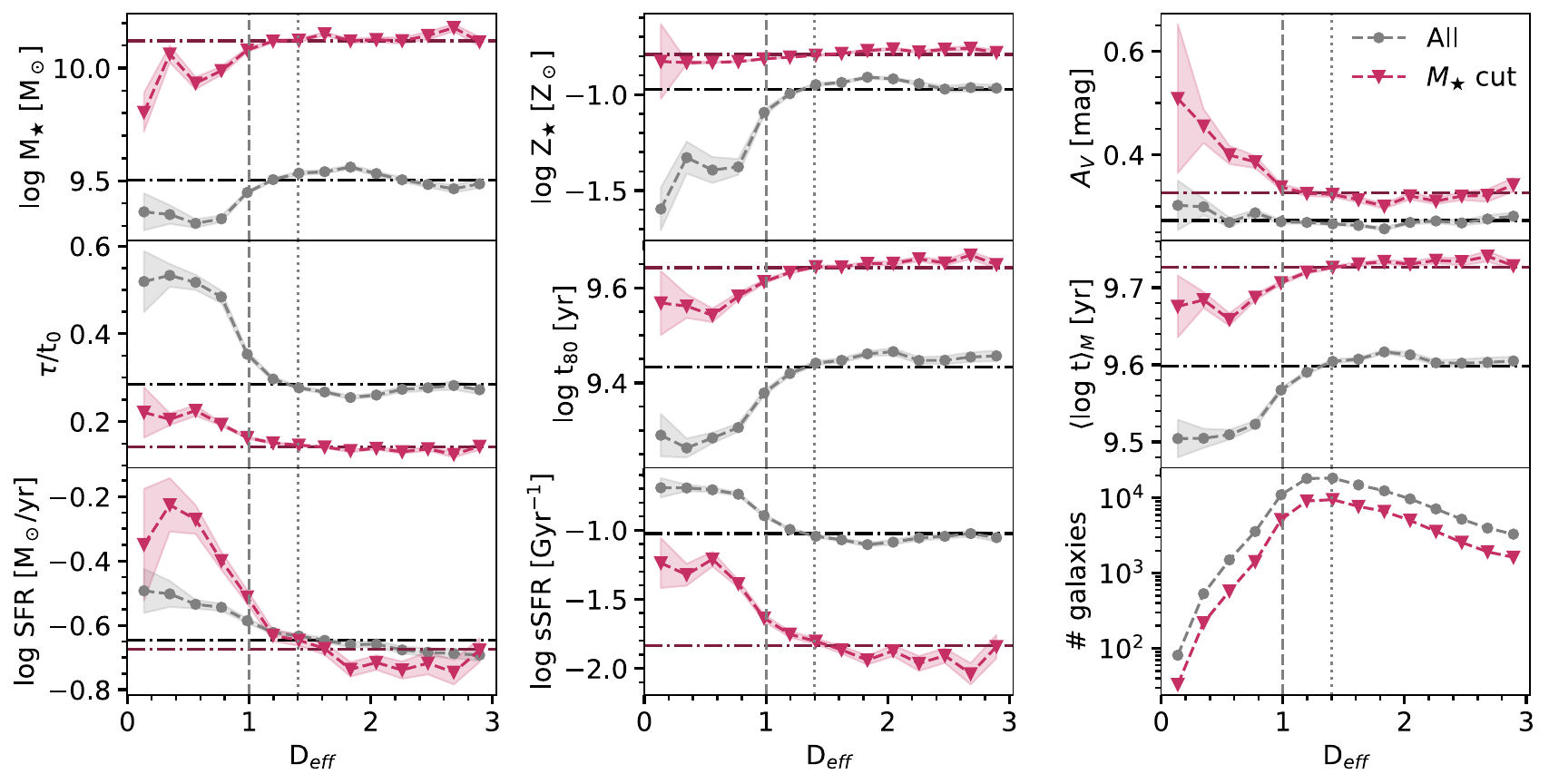}
\caption{Median properties of the galaxies as a function of their effective radial distance \reff, for the full sample (in grey) and the mass-cut sample (in pink). From left to right and top to bottom, stellar mass, metallicity, extinction, $\tau/t_0$, $t_{80}$, mass-weighted age, SFR, sSFR, and number of galaxies per \reff\ bin. The shaded area enclose the uncertainty, calculated via bootstrapping. Vertical grey lines show the limiting borders of the voids at \reff\ $=1$ (dashed) and the distance where properties converge to the median value of the whole sample at \reff~$=1.4$ (dotted). These values are marked for each property with horizontal lines for each sample.}
\label{fig:all_Reff}
\end{figure*}

Fig. \ref{fig:all_Reff} shows the stellar mass, stellar metallicity, extinction, $\tau/t_0$ ratio, $t_{80}$, mass-weighted age, SFR, and sSFR as a function of void-centric distance, for both the whole and the complete sample ($M_\star>10^{9.5}$ M$_\odot$).
Each symbol represents the median value of the galaxies that lie at each distance, in bins of \reff. The uncertainty of each measurement is marked with a shaded area around each dot, calculated via bootstrapping. The number of galaxies per \reff\ bin is shown in the last panel. We see an increase in number density with \reff, from the lower number of galaxies in the innermost bin (81 and 33) to the maximum at \reff\ $\sim1.4$ (18437 and 9516 for the mass-uncut and mass-cut samples, respectively). The shape of the curves coincides with the typical density profile of voids, which tend to have an increase in number density from their central regions up to a distance of $1-1.5$ \reff\ \citep{Hamaus2014}.

In the panels corresponding to the SFR, the sSFR, the $\tau/t_0$, and the $A_V$, we see a very similar behaviour: there is a gradual decrease as we go further from the centre of the void, a trend that stabilises once we reach a distance of \reff\ $\sim 1.4$, where there is a convergence towards the median overall value. In the case of the $M_\star$, log Z$_\star$, t$_{80}$, and $\langle\text{log t}\rangle_M$, there is instead an increase with \reff. Variations in $A_V$ do not seem to be significant for the full sample (as opposed to the complete sample). In the case of the log Z$_\star$, it is the complete sample the one that does not show significant variations with \reff.

This range of influence has already been noted in \citet{Ricciardelli2014}, where they identify the radius at \reff\ $\sim1.5$. To quantify these radial differences, we calculate the difference between the median value of each property in the inner regions of the void, \reff$_{,0}$ (\reff\ < 0.45, which would correspond to the first two bins) and the median values of the whole sample, which are calculated with bootstrapping. The number of galaxies at \reff$_{,0}$ for the full and the mass-cut samples is 615 and 252, respectively. Then, in order to obtain a dimensionless measurement to compare properties, we compute the percentage variation as this difference normalised by the median value (in linear scale). These values are given in Table \ref{table:table_deff} for each population property, and for each sample.

In the case of the full sample (without the mass cut), we find the largest variations for the sSFR, $\tau/t_0$, metallicity, SFR, t$_{80}$, and $M_\star$.
For the complete sample, with $M_\star>10^{9.5}$ M$_\odot$, we find a very significant variation for the sSFR, followed by the SFR. The $A_V$ now shows larger differences, being the fourth property with largest variation, after $\tau/t_0$ with very similar values. In this case, the differences in metallicity are the least prominent of all the properties.

\begin{table*}[]
\centering
\caption{Difference between the values corresponding to the centre of the void (\reff\ \ < 0.45) and the median of the whole sample, and percentage variation with respect to the median values, for both the full and the mass-cut complete sample ($M_\star>10^{9.5}$ M$_\odot$).}
\begin{tabular}{c|cccc}
  & \reff$_{,0}$ - median & \% Variation & \reff$_{,0}$ - median ($M_\star$ cut) & \% Variation ($M_\star$ cut) \\ \hline
log M$_\bigstar$ [M$_\odot$] & $-0.15\pm0.04$ & $-29\pm6$ & $-0.10\pm0.04$ & $-21\pm7$ \\ 
log Z$_\bigstar$ [Z$_\odot$] & $-0.40\pm0.08$ & $-60\pm7$ & $-0.04\pm0.01$ & $-9\pm2$ \\ 
$A_V$ [mag] & $0.03\pm0.02$ & $10\pm6$ & $0.13\pm0.03$ & $41\pm10$ \\ 
$\tau$/t$_0$ & $0.25\pm0.02$ & $87\pm8$ & $0.06\pm0.01$ & $45\pm8$ \\ 
log t$_{80}$ [yr] & $-0.16\pm0.02$ & $-31\pm3$ & $-0.08\pm0.02$ & $-17\pm4$ \\ 
$\langle$log t$\rangle_M$ [yr] & $-0.09\pm0.01$ & $-19\pm2$ & $-0.04\pm0.01$ & $-10\pm2$ \\ 
log SFR [M$_\odot$/yr] & $0.14\pm0.03$ & $40\pm11$ & $0.44\pm0.08$ & $175\pm51$ \\ 
log sSFR [Gyr$^{-1}$] & $0.33\pm0.02$ & $114\pm11$ & $0.52\pm0.07$ & $234\pm54$ \\ 
\end{tabular}
\tablefoot{The \% of variation is calculated as $(10^\Delta-1)\times 100$ for the properties in logarithmic scale, and as $\Delta/$median $\times100$ for $A_V$ and $\tau$/t$_0$. Median values are calculated by bootstrapping.}
\label{table:table_deff}
\end{table*}

\begin{figure}
\centering
\includegraphics[width=0.45\textwidth]{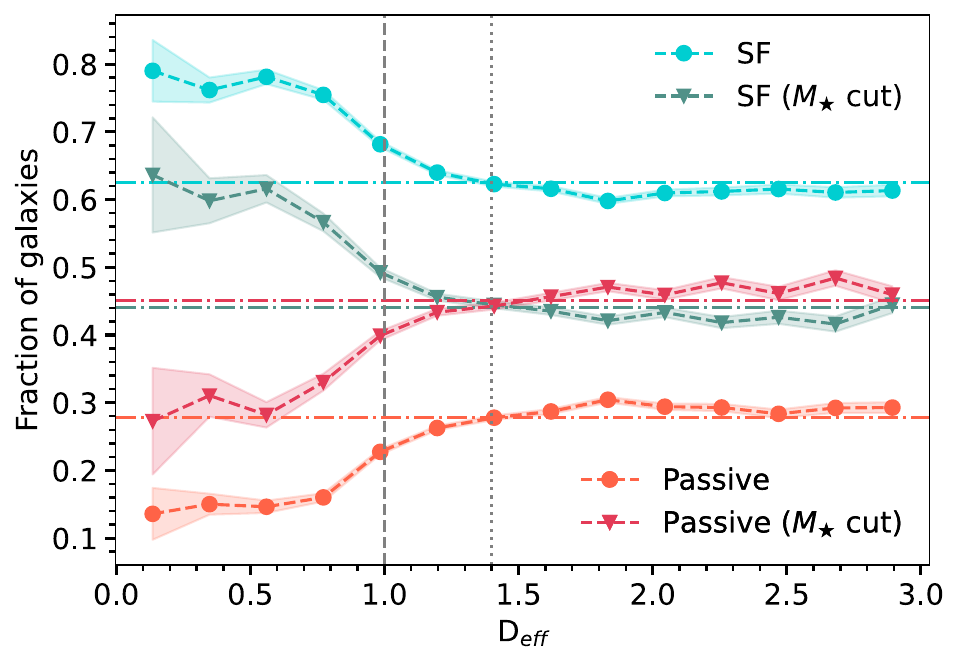}
\caption{Median fraction of star-forming (SF) and passive galaxies as a function of \reff, for the full and mass-cut samples. The shaded area corresponds to jackknife errors. See Fig. \ref{fig:all_Reff} for more details. The median overall fractions are marked with horizontal lines, with the same colour as their corresponding population.}
\label{fig:frac_SF_Reff}
\end{figure}

We can calculate the dependence of the fraction of SF and passive galaxies on the distance to the centre of the void, shown in Fig. \ref{fig:frac_SF_Reff}. As expected, the behaviour of the fractions is mirrored: the fraction of SF galaxies stays constant ($\sim0.8$) until \reff\ $\sim0.8$ and then decreases towards the outskirts of the void, while the amount of passive galaxies increases after this void-centric distance. Both the full and the mass-cut samples show very similar trends and variations. Similarly to the other properties, these trends are present until \reff\ $\sim1.4$, from where the fractions remain flat very close to the median overall value. The tendency of the fraction of SF galaxies is very similar to what was found in \citet{Ricciardelli2014} for galaxies with $M_\star>10^{9.5}M_\odot$. We can also compare with results from simulations, as is the case of \citet{Rosas-Guevara2022}. In their work, they also find a decrease for the fraction of SF galaxies, but with significantly higher values (almost one in their inner radial bin). This may be a consequence of the magnitude cut we applied to our observational sample, which removes faint, SF galaxies from the sample.

Overall, we can see a clear effect of the void environment on the evolutionary properties of galaxies, in which the distance to the centre of the void has a strong influence. Galaxies closer to the void centres seem to be less evolved, having higher SFR, sSFR, and more extended SFHs. This effect is present up to a distance \reff\ $\sim1.4$.

\subsection{Comparison with non-void galaxies} \label{Section: comp void walls}

We can directly compare the properties of our sample of void and wall galaxies. However, to make sure that the comparison is fair and to isolate the effect of the environment, we do some additional cuts. 

Stellar mass can strongly affect several evolutionary properties in galaxies \citep{Kauffmann2003, Baldry2006}, and it is known that galaxies in denser environments tend to be more massive \citep{Kauffmann2004,Crain2009}. For this reason, we adapt our wall galaxy sample to match the stellar mass distribution of the void sample, by taking pairs with the closest $M_\star$ and redshift for each void galaxy. We define as void and wall galaxies those with \reff\ < $0.8$ and \reff\ > $1.4$, respectively. Doing this, we end up with two matched samples in stellar mass and redshift of $3974$ galaxies each.

\begin{figure*}
\centering
\includegraphics[width=\textwidth]{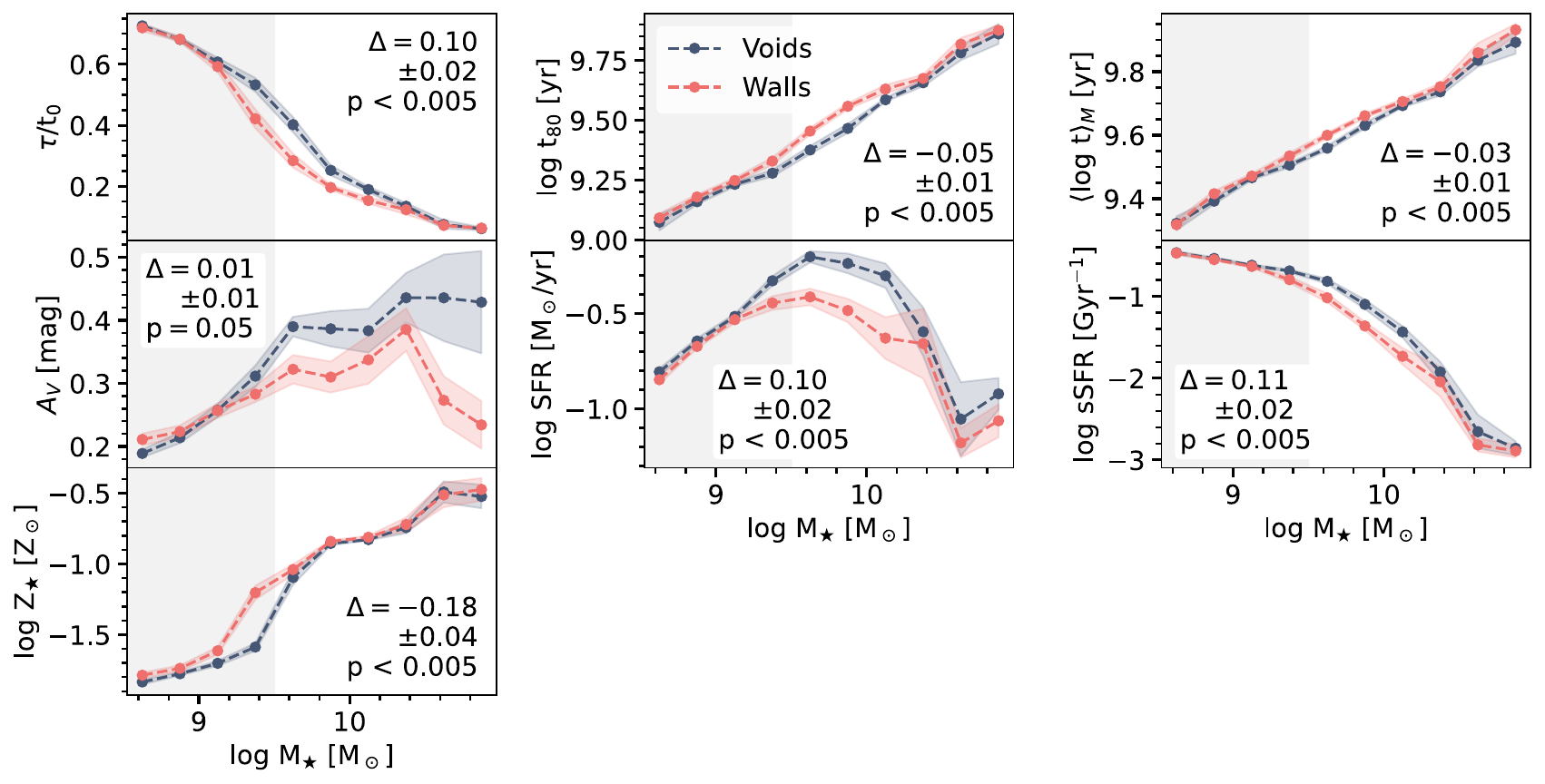}
\caption{Median properties of the galaxies as a function of their stellar mass, for the void and wall sample. From left to right and top to bottom, $\tau/\text{t}_0$, t$_{80}$, mass-weighted age, extinction, SFR, sSFR, and metallicity. The shaded area around the curves marks the uncertainty, calculated by bootstrapping. The same method is used to calculate the median difference and its uncertainty, shown at the bottom corner of each panel. The p-value of the K-S test performed on the distributions is written below. The light gray shaded area marks the mass regime in which the sample is not complete ($M_\star<10^{9.5}$ M$_\odot$).}
\label{fig:envprops_M_v_w}
\end{figure*}

Fig. \ref{fig:envprops_M_v_w} shows the median values of the properties analysed in bins of stellar mass, for the two environmental samples. To have a quantitative measurement of the differences of the distributions, we calculate the median difference $\Delta=\Delta_{\text{void-wall}}$ using bootstrapping. Additionally, we apply a K-S test on them, to assess the similarity of the distributions. This can be done through the resulting p-value, which is < 0.05 when we can reject the null hypothesis of both distributions being drawn from the same sample with a confidence level of 95\%. To take the uncertainties of each property into account, we take the median p-value from a Monte Carlo K-S test, with $N = 1000$.

We observe an increase in the SFR, sSFR, $\tau/\text{t}_0$, and $A_V$ in void galaxies, and a decrease in the metallicity. These differences are present at intermediate masses, in the range $9.1<\text{log }(M_\star/\text{M}_\odot)<10.5$, except for the metallicity, where differences are found until an upper mass limit of $9.6$ dex. In the case of the mass-weighted age and the t$_{80}$, there seem to be slight differences between the two environments for intermediate masses, although they are minimal, result backed by the resulting $\Delta=-0.03\pm0.01$ and $\Delta=-0.01\pm0.01$ dex, respectively. However, a p-value smaller than $0.05$ indicates that the differences between all distributions are statistically significant. The only exception is the $A_V$, with p = 0.05.

These findings are consistent with what was found when looking at how the properties change with the void-centric distance, and confirm that (intermediate mass) void galaxies tend to be in an earlier stage of their evolution than galaxies in denser environments. Additionally, they tell us that the differences are not due merely to a variation in stellar mass, as they persist even after removing its effect.

\begin{figure}
\centering
\includegraphics[width=0.45\textwidth]{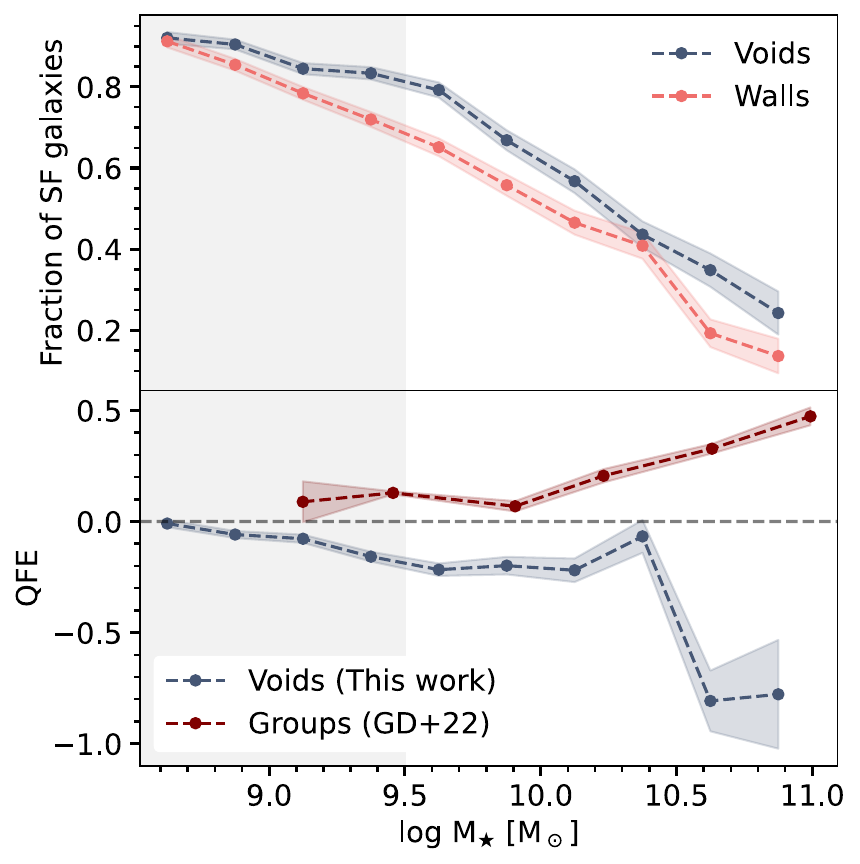}
\caption{\textit{Top:} Median fraction of SF galaxies as a function of \reff, for the void and wall sample. \textit{Bottom:} Quenching fraction excess of the void sample with respect to the wall sample (in blue). The shaded area around the curves marks the uncertainty, calculated by bootstrapping. The dark red line corresponds to the QFE in groups, from \citet{Gonzalez-Delgado2022}. The horizontal dashed line points out QFE = $0$, which correspond to both SF fractions to be equal. The light gray shaded area marks the mass regime in which the sample is not complete ($M_\star<10^{9.5}$ M$_\odot$).}
\label{fig:envSFfrac_v_w}
\end{figure}

We also compare the fraction of SF galaxies in both environments, following the same procedure explained in Sect. \ref{Section:SF fraction}. We visualise it in bins of stellar mass, shown in the top panel of Fig. \ref{fig:envSFfrac_v_w}. We can see that the most prominent differences appear in a mass range of $\log(M_\star/\text{M}_\odot)>9.1$, with a higher fraction of SF galaxies in voids. The last bin in stellar mass shows no difference, but we must keep in mind the small number of SF galaxies in such a high mass regime. 

We can calculate the quenching excess fraction (QFE), which is the relative fraction of SF galaxies in voids with respect to walls: 

\begin{equation}
   \text{QFE} = \frac{f_{\text{SF,walls}}-f_{\text{SF,voids}}}{f_{\text{SF,walls}}}
\end{equation}

The QFE in bins of stellar mass is presented in the bottom panel of Fig. \ref{fig:envSFfrac_v_w}. We can see that, for all bins of $M_\star$ except the first and the last, we have QFE < $0$. However, it becomes more noticeable for $\log(M_\star/\text{M}_\odot)>9.1$, where it reaches a nearly flat value of $\sim-0.2$. Again, high mass bins may show unreliable results, given the scarcity of high mass SF galaxies. 

The same panel shows the QFE of galaxies in groups (with a probability of association $\geq 0.7$) relative to field galaxies, obtained from \citet{Gonzalez-Delgado2022}. Although the values are not directly comparable given the different samples and methods for calculating the fractions of SF galaxies, the trend is clearly opposite to that of voids, with QFE $>0$ in every mass bin.

During the interpretation of the results of this section, we should keep in mind that we expect our sample to be biased for $M_\star<10^{9.5}$ M$_\odot$, a range that coincides with the low-mass end where differences between environments disappear. This issue is discussed in more detail in Section \ref{sect: discussion-mass}.

We repeated the same analysis taking only the SF galaxies in both samples and applying the same methodology to obtain void and wall samples matched in $M_\star$ and redshift. This time, we did not find any differences between the properties of the samples within the error ranges in any stellar mass bin. These results are summarised in Appendix \ref{app: SF}. The same behaviour was observed when taking only passive and green valley galaxies.

This phenomenon was already observed in \citet{Ricciardelli2014}. They came to the conclusion that all changes in the galaxy properties are a consequence of a higher fraction of SF galaxies in voids, with no differences within the populations of the same kind in different environments.

\section{Discussion} \label{Section: discussion}

In this section, we expand the understanding of the presented results, putting them in context with previous studies. First, we discuss the obtained radius of effect of the void environment. Then, we apply our analysis to a different LSS categorisation to compare our results with those of \citet{Rosas-Guevara2022}.
Lastly, we analyse the mechanisms behind the differences found in galaxy properties across different large-scale environments.

\subsection{Void-centric distance and galaxy properties}

In this work, we unveil the effect that the distance to the centre of the void has on the evolution of void galaxies. This is the first observational study based on DESI data, which provides the possibility of analysing lower mass galaxies in both voids and walls. Luckily, there are previous studies based on SDSS data, so we can compare with their results.

A decreasing fraction of SF galaxies with growing void-centric radius is consistently found in several other works, based on both observations and simulations \citep{Ricciardelli2014, Rosas-Guevara2022}. We would expect a similar result with morphological type, given the morphology-density relation, which shows that higher density environments are usually populated by a larger fraction of early-type galaxies. However, studies that analyse the dependence of morphological type with \reff\ show discrepancies. \citet{Ricciardelli2017} find a decreasing fraction of later-type morphologies with \reff, while \citet{Argudo-Fernandez2024} find an overall higher fraction of late-type galaxies in voids, but no correlation with \reff. A different approach was followed by \citet{Rodriguez-Medrano2023}, who studied morphology based on the concentration index (CI~=~$r_{90}/r_{50}$, where $r_{90}$ and $r_{50}$ are the radii enclosing 90\% and 50\% of the $r$-band flux, respectively). This parameter correlates with morphological type, with earlier types having higher concentration indices. They found that galaxies tend to be more concentrated towards the edge of the voids. These discrepancies could be attributed to differences in the void classification method.

Previous works have also analysed other properties of the galaxies, such as the $M_\star$, SFR, and/or sSFR, finding a gradual transition towards more evolved states with void-centric distance, which is consistent with our results \citep{Ricciardelli2014, Rodriguez-Medrano2023}. Interestingly, \citet{Ricciardelli2014} find the distance at which the values of the properties tend to converge to those of the control sample at \reff\ $\sim1.5$. We reproduce the same result, with a different sample of galaxies and selection criteria, void detection algorithm, and methodology to obtain the properties of the galaxies. 

These observational studies are based on SDSS spectroscopy. In \citet{Ricciardelli2014}, the parent sample is limited to $m_r<17.77$, a considerably brighter limit than the $m_r<19.5$ of the DESI BGS. As a consequence, SDSS-based analyses become increasingly incomplete at low stellar masses, especially at the higher end of their redshift range ($z < 0.1$). Although \citet{Ricciardelli2014} apply $1/V_{\text{max}}$ weights to correct for this incompleteness, the deeper DESI observations provide direct measurements for a much larger population of low-mass galaxies, which constitute the dominant population in voids. The DESI BGS provides a complete and unbiased sample for $M_\star>10^{9.5}$ M$_\odot$ and $z<0.09$ \citep{Hahn2024}. This allows us to obtain a more unbiased view of the environmental effect without relying as heavily on statistical corrections.

As seen throughout this study, the effect of voids can be interpreted as a lack of influence on the evolutionary properties of galaxies, compared with other environments. It can then be interesting to look at these results from a different perspective, and compare the range of influence of the void environment that we find ($\sim1.4$ \reff) to that of their neighbouring LSS environments: filaments. 

A recent work on the influence of filaments on galaxies \citep{Aguerri2026} finds their radius to be around $2.39\pm0.69$ Mpc at $0.05<z<0.1$. The radii of the voids in our sample range from $10$ to $24.5$ Mpc, with a median value at $11.9$ Mpc. The void edges (\reff\ = $1$) are then situated at that median distance, and their extra range of effect ($0.4$ \reff) corresponds to $4.7$ Mpc. This length is consistent to the mean diameter of filaments (2 $\times$ the radius of the filament, $\sim 4.78\pm1.38$ Mpc) measured by \citet{Aguerri2026}, meaning that the changes in galaxy properties occurring in these regions could be caused by the transition towards the spine of the filaments, located at the edges of the voids.
Furthermore, \citet{Aguerri2026} report that filament influence (traced by galaxy overdensity) extends to $\sim10$ Mpc, a scale similar to our median void radius. These similarities highlight the complementarity of our results.

We find our results to be complementary as well to those presented in \citet{Bulichi2024} and \citet{Zhang2025}. They find that, as galaxies approach the centres of filaments, they become more massive, redder, older, and with diminished SFRs. Despite the compatibility of these studies, void-centric distances beyond one do not correspond to any properly defined large-scale environment. Doing a formal study on the transition region between cosmic voids and filaments would require the application of dedicated filament detection algorithms, which is outside of the scope of this work.

As seen in Table \ref{table:table_deff}, the greatest differences (more than 100\% variation) are found for the sSFR in both samples, and the SFR in the mass-cut. 
Large variations are also found for the $\tau/$t$_0$ in the full sample, which are then smoothed for the mass-cut sample, given the more restricted range of values that massive galaxies can adopt to describe their SFHs. For the mass-complete sample, we find the next property with the largest variation to be $A_V$.
These results point to an increased ability of galaxies in voids to sustain star formation, which may be regulated differently, possibly linked to higher gas content \citep{Conrado2026}.

\subsection{Comparison with other LSS environments}

So far, we have categorised galaxies in just two groups, voids or walls, depending on their normalised distance to the centre of the void. This was done differently in \citet{Rosas-Guevara2022}, who, depending on the same parameter, classified galaxies into inner voids (\reff\ $< 0.8$), outer voids ($0.8\leq$ \reff\ $< 1$), walls ($1\leq$ \reff\ $< 1.4$), and skeleton (\reff\ $\geq1.4$). This work is based on data from the \textsc{eagle} simulation at $z=0$ and $M_\star>10^9$ M$_\odot$. Their classification allows differentiating the gradual changes of galaxy properties as they populate regions further from the centre of voids.

We build a sample for each of these categories, matching them in $M_\star$ and redshift to the inner void sample, as we did in Sect. \ref{Section: comp void walls}. To show the results, we calculate the median value of the analysed properties, which are shown in Table \ref{table:table_LSS}. We can see that all properties show median values which are ordered in accordance with the density of their environment: as we go from inner void to skeleton, galaxies tend to have lower SFR and sSFR, more instantaneous SFHs, older ages, and higher metallicities, and there is a lower fraction of SF galaxies. This is to be expected, as it is a different way of interpreting the results presented in Sect. \ref{section: results reff}.

\begin{table*}
\centering
\caption{Median value of the galaxy properties of each environmental sample.}
\begin{tabular}{c|cccc}
  & Inner void & Outer void & Wall & Skeleton \\ 
  & \reff\ $<0.8$ & $0.8\leq $ \reff\ $<1$ & $1\leq $ \reff\ $<1.4$ & \reff\ $\geq 1.4$ \\ \hline
$\tau$/t$_0$ & $0.50\pm0.01$ & $0.48\pm0.01$ & $0.44\pm0.01$ & $0.40\pm0.01$ \\ 
log t$_{80}$ [yr] & $9.29\pm0.01$ & $9.30\pm0.01$ & $9.33\pm0.01$ & $9.34\pm0.01$ \\ 
$\langle$log t$\rangle_M$ [yr] & $9.52\pm0.00$ & $9.52\pm0.00$ & $9.54\pm0.00$ & $9.54\pm0.01$ \\ 
$A_V$ [mag] & $0.28\pm0.01$ & $0.27\pm0.01$ & $0.26\pm0.01$ & $0.26\pm0.01$ \\ 
log SFR [M$_\odot$/yr] & $-0.54\pm0.01$ & $-0.57\pm0.01$ & $-0.60\pm0.01$ & $-0.64\pm0.01$ \\ 
log sSFR [Gyr$^{-1}$] & $-0.72\pm0.01$ & $-0.74\pm0.01$ & $-0.78\pm0.02$ & $-0.83\pm0.02$ \\ 
log Z$_\star$ [Z$_\odot$] & $-1.35\pm0.04$ & $-1.36\pm0.04$ & $-1.21\pm0.03$ & $-1.17\pm0.03$ \\ 
SF fraction & $0.76\pm0.01$ & $0.74\pm0.01$ & $0.71\pm0.01$ & $0.68\pm0.01$ \\ 
\end{tabular}
\tablefoot{The uncertainties are calculated by bootstrapping, except in the case of the fraction of star-forming galaxies, which are obtained via jackknife. Uncertainties smaller than $0.005$ are given as $0.00$ for brevity.}
\label{table:table_LSS}
\end{table*}

This result, however, does not agree with that of \citet{Rosas-Guevara2022}. They find no differences in the dependence on the sSFR with $M_\star$ regardless of their cosmic web location. Specifically, inner and outer void galaxies with intermediate masses ($9.75< \log ( M_\star/$ M$_\odot)<10.25$) have lower sSFR than their counterparts in walls and the skeleton. This finding contradicts the clear trend we observe, where sSFR decreases steadily with environmental density. Moreover, the largest differences we find occur precisely in the mass range that encompasses their intermediate-mass bin.
 
When they examine the quenched galaxy fraction, they find it to be lower in inner void regions for almost all mass bins. Given the anti-correlation between the quenched and SF galaxy fractions, this is in agreement with our results. They find an increase in the quenched fraction for galaxies only for inner and outer void regions in the mass range ($9.75< \log ( M_\star/$ M$_\odot)<10.25$), which they associate with AGN feedback that becomes effective in that mass range. However, our data do not reproduce this result.

Discrepancies between our results and theirs may arise from several factors: differences in methodology, the nature of the data (observational versus simulated), or sample size. This last factor directly affects the ability to detect significant trends. In our case, each environmental sample contains $3974$ galaxies. In their study, the smallest environmental bin (inner voids) comprises only $513$ galaxies.

\subsection{Stellar mass and galaxy properties} \label{sect: discussion-mass}

The rapid transition from bluer and SF to redder and passive galaxies is caused by the cessation of star formation, called quenching. There are several mechanisms that can drive it, which are mainly classified as mass or environmental quenching \citep{Peng2010}. When the halting of the star formation is due to internal processes, such as AGN feedback, we refer to mass quenching. Environmental quenching, on the other hand, is caused by effects external to the galaxy, such as interaction with the intergalactic medium or other galaxies. Although high-density environments can sometimes cause a temporary enhancement of the SFR, it tends to heat and remove the gas from galaxies in the long term, leading to the cessation of the SFR \citep{Davies2015,Lisenfeld2017, Joshi2019}. 

We have seen in Sect. \ref{Section: comp void walls} that the void environment has a different effect on the evolution of galaxies depending on their stellar mass. This is an effect that has already been observed in previous works. \citet{Parente2024} showed, using both observational data and simulations ($z<0.1$), that there is a certain critical mass of $\sim10^{10.8}$ M$_\odot$ that separates the regime in which the environmental quenching dominates (at lower masses) from the mass quenching regime (at higher masses). A similar behaviour was found in \citet{Conrado2024}. Additionally, we extended the study to see how the void environment affects different regions of the galaxies. We also found this mass threshold at $\sim10^{10.5}$ M$_\odot$, which was much more noticeable for the outer parts of galaxies. 

The results presented in this work are coherent with these two previous studies. While no environmental effects are noticeable at high mass ($\gtrsim10^{10.4}$ M$_\odot$), the extension towards lower mass regimes in this study has shown that intermediate-mass galaxies exhibit signs of slower evolution.

An exception to this rule appears for low mass galaxies ($\lesssim10^{9.1}$ M$_\odot$). This mass regime corresponds to dwarf galaxies. We would expect dwarf galaxies to be heavily influenced by their environment \citep{Wetzel2014}, but this does not seem to be the case regarding voids. Previous studies find dwarf void galaxies to have higher SFR or sSFR \citep{Beygu2016A, Moorman2016}. Conversely, other studies find no difference in the metallicity of dwarf galaxies in voids \citep{Douglass2017}. In addition, recent evidence of isolated quenched \citep{Bidaran2025} and dispersion-supported \citep{delosReyes2023} dwarf galaxies in voids seems to defy the idea of the evolution of galaxies being purely driven by environment.

In our case, this effect may be merely a consequence of the biased sample in the low-mass regime. 
As studied in \citet{Hahn2024}, the DESI BGS sample is complete for $M_\star>10^{9.5}$ M$_\odot$ in our redshift range. The colour-dependent incompleteness of our sample excludes red dwarf galaxies, which are likely more common in higher density environments. This could disrupt the apparent similarity between environments. We therefore conclude that the sample analysed in this study cannot be used to draw reliable conclusions about void dwarf galaxies.

As in \citet{Ricciardelli2014}, they did not find differences in the properties of galaxies of the same population type (SF, green valley, or passive) between environments. This can lead to the conclusion that the only effect of the void environment is a higher fraction of SF galaxies (and therefore slower mean evolution). 

However, \citet{Conrado2024,Conrado2026} found evidence of other variables playing a key role, such as galaxy morphology. We found early-type spirals (Sa and S$0$ morphologies) to show elevated SFR and sSFR at fixed stellar mass, which could point to that the quenching and morphological transformation timescales are different in the case of voids. It would be interesting to repeat this study taking into account the effect that the Hubble type has on galaxy populations. 

Additionally, we analysed the spatially resolved properties of galaxies, and showed that the outer parts of spirals are more affected by the void environment. A spatially resolved study with a sample large enough to carry out a statistical study as a function of \reff\ would clear up many of the unknowns regarding the true influence of cosmic voids on galaxy evolution. J-PAS is ideally suited for studies of this kind. The voids analysed in this work have a median radius of $R_v = 11.7$ Mpc and are located at a median redshift $z=0.05$, which corresponds to a median area of $\sim32$ deg$^2$ in the sky. The current internal data release (IDR) of J-PAS covers a total area of $\sim29$ deg$^2$, distributed around $4$ seeds (four starting regions on the sky), with more than $5$ deg$^2$ of contiguous area in each region. However, none of these fields coincides with cosmic void regions. In the future, the survey will ultimately cover a much larger sky area ($\sim8000$ deg$^2$, \citealt{Benitez2014}). We will therefore need to wait for our regions of interest, which may also include filamentary structures, to be observed.

\section{Summary and conclusions} \label{Section: conclusions}

We analysed the properties of the BGS galaxies in DESI DR1, selecting those with $m_r<19.5$ and $0.035<z<0.08$. Their spectra were convolved with the J-PAS filter system to improve the S/N and minimise computational time. After applying aperture and galactic extinction corrections (based on the photometric DESI Legacy Survey), we fitted the spectra with \bayseagal, a parametric SED fitting algorithm optimised for J-PAS-like data. From these fits, we obtained stellar mass, extinction, metallicity, ages, SFR, sSFR, and two parameters to characterise the SFH: $\tau/\text{t}_0$, which describes the shape of the tau-delayed SFH, and t$_{80}$, the age at which the galaxy grew $80$\% of its mass. With $M_\star$ and SFR measured, we fitted the SFMS and computed each galaxy's distance to it. This distance allows us to determine the fraction of SF and passive galaxies ($\Delta$SFMS > -0.62 dex). 

Separately, we cross-match our galaxy sample with the DESIVAST void catalogue to position each galaxy within the void network. This yields \reff, defined as the distance to the nearest void centre normalised by the void radius. We classify galaxies with \reff\ < $0.8$ as void galaxies and analyse their properties as a function of \reff. Finally, we construct a control sample of "wall" galaxies with \reff\ > $1.4$, matched to the void sample in both stellar mass and redshift. For a fairer interpretation of the results, we analyse two samples in parallel: the full sample, and a mass-complete sample, which contains the galaxies with $M_\star>10^{9.5}$ M$_\odot$, the mass completeness limit for galaxies in our redshift range \citep{Hahn2024}.

The main conclusions of this work can be summarised as:
\begin{itemize}
   \item Compared to the whole sample, void galaxies exhibit lower $M_\star$, mass-weighted metallicities and ages, more extended SFHs, and higher SFR and sSFR. The extinction shows higher values only in the mass-cut sample.
   \item These trends are visible when examined as a function of \reff\: as we move closer to the centre of the voids, galaxies tend to be less massive, younger, have lower metallicities and higher SFR, sSFR, and extinction, and more extended SFHs. We also find a higher fraction of SF galaxies, which declines after \reff\ $\sim0.8$.
   \item These changes are gradual and reach beyond the edges of the voids (\reff\ = $1$). We estimate the distance of effect of the void environment at \reff\ $\sim1.4$, which is the distance at which the trends converge to the median value of the whole sample.
   \item Comparing with the $z$ and $M_\star$ matched control sample, void galaxies keep showing this behaviour in the mass range $9.1<\log(M_\star/\text{M}_\odot)<10.5$. Galaxies above that mass threshold are less affected by the void environment (predominant mass quenching). Dwarf red galaxies ($M_\star<10^{9.5}$ M$_\odot$) are underrepresented in our sample, leading to similar populations in either sample.
   \item When comparing the properties of the SF galaxies of both environmental samples, the differences between them disappear. This means that the differences found in other properties derive from a high fraction of SF galaxies in voids.
\end{itemize}

This study evidences the influence of the void environment on galaxy evolution, leading to a higher fraction of SF galaxies, which is directly related to slower evolution. This effect varies depending on the position of the galaxies within the voids, those closer to their centre being the most affected by it. We find a $M_\star$ dependence as well, showing that environmental quenching is more efficient in the mass range $9.1<\log(M_\star/\text{M}_\odot)<10.5$. 

A study of the spatially resolved properties of void galaxies, also as a function of \reff, would clarify whether the main effect of voids is just an increased fraction of SF galaxies, given the evidence of voids affecting more strongly the outer parts of galaxies \citep{Conrado2024,Conrado2026}. This project can be carried out following a methodology similar to the one proposed here, once the J-PAS survey has reached a stage with greater sky coverage, encompassing cosmic voids and their surrounding filamentary structures.

\begin{acknowledgements} 
A.C., R.G.D., R.G.B., G.M.S, J.R.M, and L.D.G. acknowledge financial support from the Severo Ochoa grant CEX2021-001131-S funded by MCIN/AEI/ 10.13039/501100011033, PID2022-141755NB-I00, and PID2025-173901NB-I00. 
M.A-F. acknowledges support from the Emergia program (EMERGIA20\_38888) from Consejer\'ia de Universidad, Investigaci\'on e Innovaci\'on de la Junta de Andaluc\'ia.
I.P. acknowledges support from the research project PID2023-149578NB-I00 funded by  the Ministerio de Ciencia, Innovación y Universidades.
G.T.R. acknowledges financial support from the research project PRE2021-098736, funded by MCIN/AEI/10.13039/501100011033 and FSE+.
This research made use of {\sc astropy}, a community-developed core {\sc python} (\url{http://www.python.org}) package for Astronomy \citep{Astropy2013,Astropy2022}; 
{\sc matplotlib} \citep{matplotlib2007}; {\sc numpy} \citep{numpy2020}; {\sc scipy} \citep{scipy2020}; {\sc pandas} \citep{pandas2010}; and {\sc seaborn} \citep{seaborn2021}.
This research used data obtained with the Dark Energy Spectroscopic Instrument (DESI). DESI construction and operations is managed by the Lawrence Berkeley National Laboratory. This material is based upon work supported by the U.S. Department of Energy, Office of Science, Office of High-Energy Physics, under Contract No. DE–AC02–05CH11231, and by the National Energy Research Scientific Computing Center, a DOE Office of Science User Facility under the same contract. Additional support for DESI was provided by the U.S. National Science Foundation (NSF), Division of Astronomical Sciences under Contract No. AST-0950945 to the NSF’s National Optical-Infrared Astronomy Research Laboratory; the Science and Technology Facilities Council of the United Kingdom; the Gordon and Betty Moore Foundation; the Heising-Simons Foundation; the French Alternative Energies and Atomic Energy Commission (CEA); the National Council of Humanities, Science and Technology of Mexico (CONAHCYT); the Ministry of Science and Innovation of Spain (MICINN), and by the DESI Member Institutions: www.desi.lbl.gov/collaborating-institutions. The DESI collaboration is honored to be permitted to conduct scientific research on I’oligam Du’ag (Kitt Peak), a mountain with particular significance to the Tohono O’odham Nation. Any opinions, findings, and conclusions or recommendations expressed in this material are those of the author(s) and do not necessarily reflect the views of the U.S. National Science Foundation, the U.S. Department of Energy, or any of the listed funding agencies.
\end{acknowledgements}

\bibliographystyle{aa}
\bibliography{bibliography}

\begin{appendix}

\section{Error scaling} \label{app: error scale}

After the first \bayseagal\ fit (see Sect. \ref{Section: method}), we realised that the observational errors of the synthetic photometry, obtained by error propagation of the photometry calculation, were being underestimated, especially for the brighter sources.

The uncertainty of each synthetic magnitude is obtained by propagating the error vector of the spectrum through the filter curve. Because a filter averages over $\sim180$ spectral pixels, this uncertainty is the pixel uncertainty reduced by $\sim13$, and it accounts only for the photon noise. The residuals with respect to the model also contain the spectrophotometric calibration uncertainty, sky-subtraction residuals and the limitations of the model itself, which are coherent across a filter and therefore do not average down, acting as an approximately constant floor in magnitude. Since the photon-noise term decreases for brighter sources while this floor does not, the ratio between the residuals and the propagated errors increases with brightness. The same effect, with the same origin, is found in the synthetic photometry derived from Gaia XP spectra \citep{DeAngeli2023, Gaia2023}. 

As a consequence, the values of $\chi^2$ resulting from the fit were overestimated and did not correlate with the quality of the model, and therefore could not be used as a means to discern between good and bad fits. Additionally, having larger uncertainties in the input parameters allows for the exploration of a broader parameter space. Underestimated errors tighten the constraints of the likelihood function, forcing the optimisation algorithm into local minima that may not correspond to the best solution. This can lead to wrong results.

\begin{figure}[h!]
\centering
\includegraphics[width=0.45\textwidth]{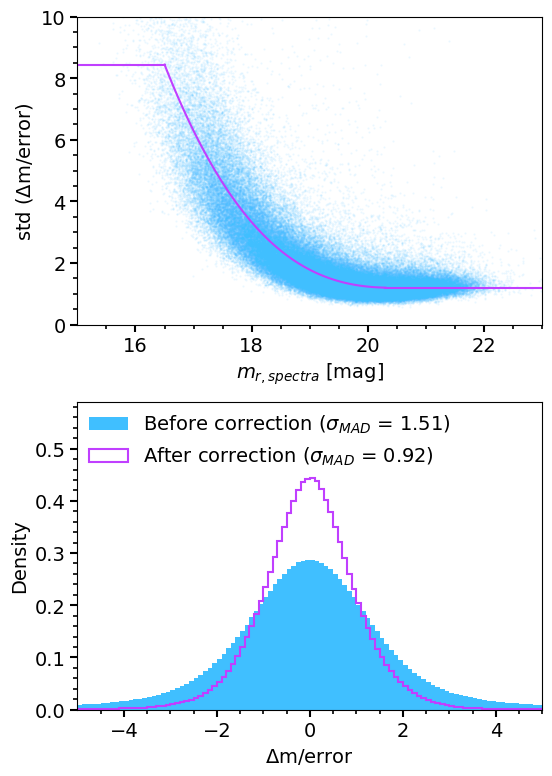}
\caption{\textit{Top:} standard deviation of the residual $\Delta \ m=m_{\text{obs}}-m_{\text{syn}}$ over the observed error, against the r-band magnitude measured in the spectrum (before aperture correction), for each galaxy in our sample. The purple curve defines the scale factor as a function of $m_r$, obtained by fitting a $3$rd-degree polynomial to the data in the range $16.5-20.3$ mag. \textit{Bottom:} histograms with the distributions of $\Delta$m over the error, for both the fit with uncorrected and corrected errors.}
\label{fig:error_scale}
\end{figure}

To overcome this issue, we adopt a fully empirical approach, which takes into account both the floor and photon-noise terms. For each spectrum in our sample, we calculate the standard deviation of the residual --- the subtraction between the observed (the synthetic J-spectra) and the model (the \bayseagal\ fit) magnitudes, $\Delta m$ --- over the error, on the unmasked filters. The distribution of this value should have its mean around $1$ if the errors were correctly estimated. Given the correlation between this issue and the brightness of the source, we decide that the correction should be regulated by the magnitude in the $r$ band of each spectrum ($m_{r,\text{spectra}}$), before aperture correction. The top panel of Fig. \ref{fig:error_scale} shows the distribution of the standard deviation of the residual over the error against $m_{r,\text{spectra}}$, as well as the correction factor applied to the errors as a function of $m_{r,\text{spectra}}$. The bottom panel displays the histograms of $\Delta$m over the error, before and after applying the error scaling. We can see that the standard deviation, calculated from the median absolute deviation (MAD) as $\sigma_{\text{MAD}} \approx 1.4826 \times \text{MAD}$, evidences the underestimation of the errors before the correction, an issue that is solved after the correction with a $\sigma$ much closer to one.

The scaling factor as a function of $m_{r,\text{spectra}}$ is obtained by fitting a $3$rd-degree polynomial to the distribution. To prevent this value from becoming too large, we define a lower limit of $16.5$ mag, from which the scaling factor becomes constant. The same is done beyond an upper limit of $20.3$ mag.  Once we have defined the scaling function, we apply it by multiplying the error vector of each source by the corresponding factor, according to their $m_{r,\text{spectra}}$. Then, we repeat the fit.

\FloatBarrier

\section{Fit quality} \label{app: fit QC}

\begin{figure*}[h!]
\centering
\includegraphics[width=\textwidth]{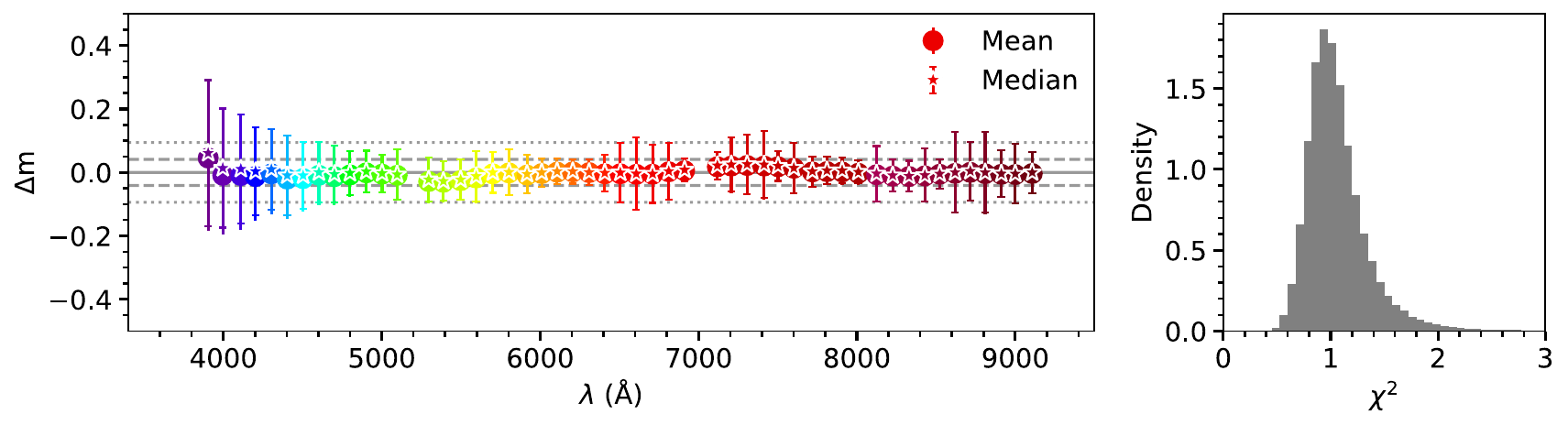}
\caption{\textit{Left}: Mean and median residue and error of each photometric filter, for the whole analysed sample. The horizontal grey lines mark the mean error (dashed) and the mean plus one standard deviation of the error (dotted). \textit{Right}: Histogram of the $\chi^2$ resulting from the fit.}
\label{fig:mean_res_bsg}
\end{figure*}

The mean and median residuals of the \bayseagal\ fit for each photometric filter are shown in the left panel of Fig. \ref{fig:mean_res_bsg}, with error bars marking the mean and median errors, respectively. The residuals $\Delta m$ are very close to zero for all filters, though bluer wavelengths exhibit larger errors, a feature inherited from the spectra, which tend to be noisier in the blue. Some filters do not appear in the plot because they are masked during the fit for all galaxies: the first two filters and the last (masked due to unreliability), as well as those coinciding with strong emission lines (around \Ha\ and \oiii). The horizontal lines mark zero (reference), the mean error ($\langle e \rangle =0.04$ mag), and the mean error plus one standard deviation ($\langle e \rangle + \sigma(e)=0.09$ mag). The right panel of the same Fig. shows the distribution of the reduced $\chi^2$ resulting from the fit. As expected, it is centred on one, with a slight dispersion.

\FloatBarrier

\section{Properties of SF galaxies} \label{app: SF}

In Sect. \ref{Section: comp void walls}, we compare a sample of galaxies in voids (\reff\ < 0.8) to those outside (\reff\ > 1.4), referred to as walls, finding evidence of galaxies in voids showing signs of slower evolution. To investigate the reason behind this phenomenon, we repeat the methodology of said section, but only selecting SF galaxies in each environmental sample. 

After building a control sample of wall SF galaxies matched in stellar mass and redshift, we calculate the median differences ($\Delta_{\text{void-wall}}$) and percentage variation with respect to the mean value of the void galaxy distribution for each of the analysed properties. Additionally, we compute a Monte Carlo K-S test of the distributions and calculate the p-value. These results are shown in Table \ref{table:table_comp_SF}.

\begin{table}[hbt!]
\centering
\caption{Comparison between the sample of star-forming galaxies in voids (\reff\ < 0.8) and walls (\reff\ > 1.4).}
\begin{tabular}{c|ccc}
  & $\Delta_{\text{void-wall}}$ & \% Variation & p-value \\ \hline
$\tau$/t$_0$ & $0.00\pm0.01$ & $0.13\pm1.56$ & $0.50$ \\ 
log t$_{80}$ [yr] & $-0.00\pm0.01$ & $0.77\pm1.77$ & $<0.005$ \\ 
$A_V$ [mag] & $-0.03\pm0.01$ & $9.69\pm3.07$ & $0.07$ \\ 
$\langle$log t$\rangle_M$ [yr] & $-0.00\pm0.01$ & $0.11\pm1.33$ & $0.57$ \\ 
log SFR [M$_\odot$/yr] & $-0.00\pm0.01$ & $0.62\pm3.25$ & $0.45$ \\ 
log sSFR [Gyr$^{-1}$] & $0.00\pm0.01$ & $0.26\pm2.25$ & $0.53$ \\ 
$\langle$log Z$\rangle_M$ [Z$_\odot$] & $-0.12\pm0.03$ & $32.58\pm9.68$ & $0.04$ \\ 
\end{tabular}
\tablefoot{The columns show the median difference and its uncertainty, calculated by bootstrapping, the percentage variation with respect to the median value for the void galaxy sample (see Table \ref{table:table_deff}), and the p-value resultant from a Monte Carlo two-sample K-S test ($N = 1000$).}
\label{table:table_comp_SF}
\end{table}

Most properties show null or very small differences, backed up by no significant variation percentages. Two exceptions of the case are the extinction and the metallicity, which have slightly higher variation and differences aligned with lower values in void galaxies. P-values are also generally large, with only the metallicity and t$_{80}$ being < 0.05. This last case may draw attention, but given the null median difference, we cannot reach any meaningful conclusion. Even the differences found for the properties with higher $\Delta$ appear insignificant compared to those obtained when comparing the full sample (not only a selection of SF galaxies), as seen in Table \ref{table:table_deff}.

This result coincides with what was found by \citet{Ricciardelli2014}, leading us to conclude that the differences found are just a consequence of a higher fraction of star-forming galaxies as we approach the centre of voids.

\end{appendix}
\end{document}